\documentclass[10pt,twocolumn]{article}
\usepackage[a4paper,margin=1.8cm,columnsep=0.7cm]{geometry}
\usepackage[T1]{fontenc}
\usepackage[utf8]{inputenc}
\usepackage{lmodern}
\usepackage{amsmath,amssymb,graphicx,booktabs}
\usepackage[font=small,labelfont=bf]{caption}
\usepackage[round,authoryear]{natbib}
\usepackage[colorlinks,allcolors=blue]{hyperref}
\newsavebox{\fitbox}
\newcommand{\fitwidth}[1]{\sbox{\fitbox}{#1}\ifdim\wd\fitbox>\linewidth\resizebox{\linewidth}{!}{\usebox{\fitbox}}\else\usebox{\fitbox}\fi}
\newcommand{\kms}{\ensuremath{\mathrm{km\,s^{-1}}}}
\newcommand{\Rsun}{\ensuremath{\mathrm{R}_\odot}}
\newcommand{\Msun}{\ensuremath{\mathrm{M}_\odot}}
\providecommand{\micron}{\ensuremath{\mu\mathrm{m}}}
\providecommand{\arcsec}{\ensuremath{^{\prime\prime}}}
\newcommand{\ion}[2]{#1\,\textsc{\romannumeral #2}}

\begin{document}
\twocolumn[{%
\begin{center}
{\LARGE\bfseries Probing Be-Disk Structure and the Disk Contribution to the Optical--NIR Continuum of LS~I~+61~303 with DOT/TANSPEC\par}
\vspace{1.2em}
{\large Sayantan Bhattacharya\textsuperscript{1}, Sudip Bhattacharyya\textsuperscript{1}, Aman Kaushik\textsuperscript{1}, Tarak Chand\textsuperscript{2,3}, Koshvendra Singh\textsuperscript{4,2}, and Saurabh Sharma\textsuperscript{2}\par}
\vspace{0.8em}
{\small\itshape \textsuperscript{1}Department of Astronomy and Astrophysics, Tata Institute of Fundamental Research, Homi Bhabha Road, Mumbai 400005, India\\
\textsuperscript{2}Aryabhatta Research Institute of Observational Sciences (ARIES), Manora Peak, Nainital, India\\
\textsuperscript{3}M.J.P. Rohilkhand University, Bareilly-243006, India\\
\textsuperscript{4}Centre for Astrophysics Research, University of Hertfordshire, Hatfield, AL10 9AB, UK\par}
\vspace{0.6em}
{\small E-mail: \href{mailto:sayantan.bhattacharya@tifr.res.in}{\texttt{sayantan.bhattacharya@tifr.res.in}}\par}
\end{center}
\vspace{0.5em}
\begin{center}\begin{minipage}{0.86\textwidth}
\begin{center}\bfseries Abstract\end{center}
\small We present optical--near-infrared (0.55--2.4~\micron) TIFR--ARIES Near-infrared Spectrometer (TANSPEC) spectra of the $\gamma$-ray binary LS~I~+61~303 from the 3.6~m Devasthal Optical Telescope (DOT) on 2026 February 12 and 27 ($\phi_{\rm TG}=0.68\pm0.07$ and $0.25\pm0.07$); only the second is flux calibrated. Both observations show double-peaked H$\alpha$ ($\mathrm{EW}\approx-11$ to $-12$~\AA) and \ion{He}{1}~$\lambda$10830 ($\mathrm{EW}\approx-12$ to $-15$~\AA) emission, with \ion{He}{1} peaks 1.2--1.3 times further apart, indicating a more compact line-forming region or line opacity. For the assumed stellar radius ($6.7\pm0.9$~\Rsun) and distance ($2.55\pm0.20$~kpc), a reddened B0\,V photosphere falls well short of the observed energy distribution; an empirical disk excess supplies 33--44\% of the $V$-band and 65--75\% of the $K$-band light, depending on the unmeasured stellar radius. The H$\alpha$ peak separation gives a Keplerian disk radius of 13--54~\Rsun\ for inclinations of 25--60$^\circ$, and equivalent-width relations give 31--54~\Rsun, against a periastron separation of 42--44~\Rsun\ ($e=0.54$) or $\geq72$~\Rsun\ ($e\leq0.2$); the absence of Type~I-like X-ray outbursts is uninformative about the compact object unless the disk is large and the orbit eccentric. After anchoring the wavelength scales to telluric lines, the 12 February profiles show extra red emission at $\approx+440$--480~\kms\ in both lines, at the phase of a reported H$\alpha$ shoulder but a tenth as strong and half as wide in H$\alpha$; it is a single-epoch candidate.

\end{minipage}\end{center}
\vspace{1.5em}}]

\section{Introduction}\label{sec:intro}

LS~I~+61~303 is a high-mass binary that consists of a rapidly rotating B0\,Ve star and a compact object, most likely a neutron star given the radio pulsations reported by \citet{weng22}, although an unrelated pulsar along the line of sight is not formally excluded and the nature of the object is not settled, in an eccentric 26.496~d orbit \citep{gregory02,casares05,aragona09}. The system is one of the few known $\gamma$-ray binaries. Whether its high-energy emission is powered by accretion onto the compact object or by the interaction of a pulsar wind with the stellar wind and disk has been debated, and a magnetar-like event has been reported from its direction \citep{torres11}. Because the compact object moves through, or close to, the Be decretion disk, the disk is both the reservoir for accretion and the target of any pulsar-wind interaction, and its size and structure are central to the interpretation.

The H$\alpha$ line has been the main probe of the disk. \citet{grundstrom07} found a long-term mean H$\alpha$ equivalent width of $-11.7\pm2.5$~\AA, and argued that the disk radius corresponds to the $n=4$ resonant truncation radius, with the largest equivalent widths limited by the periastron separation. \citet{mcswain10} found evidence for a spiral density wave in the disk near periastron and a transient, redshifted H$\alpha$ shoulder between periastron and apastron, seen at $\phi_{\rm TG}=0.59$--0.73 with a fitted velocity of 300--443~\kms\ at $\phi_{\rm TG}=0.59$--0.63. \citet{zamanov16} compared the H$\alpha$ and H$\beta$ peak separations with the orbital separation and concluded that the compact object comes into contact with the outer parts of the disk at periastron. The orbit itself is debated: radial velocities give $e=0.54\pm0.03$ \citep{aragona09}, whereas optical polarimetry favors $e<0.2$ with periastron near $\phi\approx0.6$ \citep{kravtsov20}.

Near-infrared spectra, in which the disk contributes much of the continuum and in which lines such as \ion{He}{1}~$\lambda$10830 can probe other regions of the disk than H$\alpha$, have received less attention than optical H$\alpha$ monitoring in the previous studies. Here we present two epochs of cross-dispersed TANSPEC spectroscopy covering 0.55--2.4~\micron\ (Section~\ref{sec:obs}). We measure the line characteriztics and model the disk dynamics (Section~\ref{sec:res}), fit the spectral energy distribution to separate the stellar and disk contributions, and test how robust that separation is. We also compare the two orbital phases quantitatively. Section~\ref{sec:disk} discusses the results in the context of disk truncation and the orbit of the binary, and Section~\ref{sec:conc} summarizes the entire work. We state explicitly where the data do not discriminate between alternatives as well.

\section{Observations and data reduction}\label{sec:obs}

\subsection{Observations}
LS~I~+61~303 was observed with the TIFR--ARIES Near-infrared Spectrometer \citep[TANSPEC;][]{sharma22} on the 3.6~m Devasthal Optical Telescope (DOT) in its cross-dispersed mode (0.55--2.5~\micron, ten orders), on 2026 February 12 (0.5\arcsec\ slit; 8 frames, 1121~s) and 2026 February 27 (1.0\arcsec\ slit; 22 frames, 2053~s). On the second night we also observed the G191B2B (flux standard; 4 frames) and HD~19439 (telluric standard; 15 frames) with the same configuration. The standard star observations were not usable on February 12. Table~\ref{tab:log} gives the observing log. Orbital phases are computed with $P=26.4960\pm0.0028$~d \citep{gregory02} and the reference epoch $T_0={\rm JD}\,2443366.775$ of \citet{taylor82}, as used by \citet{aragona09}. Periastron then falls at $\phi_{\rm TG}=0.275$. The epochs are 669 cycles from $T_0$, so the period uncertainty alone gives a phase uncertainty of $\pm0.07$: the two epochs are at $\phi_{\rm TG}=0.25\pm0.07$ (27 February) and $0.68\pm0.07$ (12 February). The 27 February phase therefore straddles periastron. The central value for 12 February lies inside the interval $\phi_{\rm TG}=0.59$--0.73 in which \citet{mcswain10} observed a transient red shoulder in H$\alpha$, but the uncertainty is comparable to the width of that interval itself.

\begin{table*}[tbp]
\centering
\caption{DOT/TANSPEC observing log. \label{tab:log}}
\footnotesize
\fitwidth{%
\begin{tabular}{llccccccc}
\toprule
Date (UT) & Target & Slit & Frames $\times$ exp. & Total exp. & UT range & Airmass & $\phi_{\rm TG}$\textsuperscript{a} \\
 &  & (\arcsec) & (s) & (s) & (h:m) &  & \\
\midrule
2026-02-12 & LS I +61 303 & 0.5 & 8 $\times$ 89--147 & 1121 & 13:49--15:05 & 1.26--1.41 & 0.68$\pm$0.07 \\
2026-02-27 & LS I +61 303 & 1.0 & 22 $\times$ 79--147 & 2053 & 14:54--15:32 & 1.56--1.74 & 0.25$\pm$0.07 \\
2026-02-27 & G191B2B (flux standard) & 1.0 & 4 $\times$ 58 & 232 & 16:03--16:06 & 1.27--1.28 & \ldots \\
2026-02-27 & HD 19439 (telluric standard) & 1.0 & 15 $\times$ 16 & 237 & 15:50--15:53 & 1.69--1.70 & \ldots \\
\bottomrule
\end{tabular}}
\par\smallskip
\begin{minipage}{0.96\linewidth}\footnotesize
\textsuperscript{a} Orbital phase at mid-observation for $P=26.496$ d and $T_0={\rm MJD}\,43366.275$ (periastron at $\phi_{\rm TG}=0.275$; \citealt{aragona09}).\par
\end{minipage}
\end{table*}

\subsection{Spectral Data Reduction}\label{sec:red}
Slope images (produced by the observatory's HxRG up-the-ramp processing, \texttt{hxrgproc} \citep{reji2026pytanspec}) were flat-fielded with a normalized continuum-lamp flat, cleaned of cosmic rays, and interpolated over bad pixels. Spectra were extracted in a $\pm4$-pixel aperture, with the sky estimated from a linear fit to two 7-pixel bands offset by 15 pixels from the trace, and wavelength-calibrated order by order against Ar+Ne arc-lamp templates (the resulting wavelength scale is examined in Section~\ref{sec:nights}). The ten orders were merged at fixed wavelength boundaries (5500, 5800, 6250, 7100, 7800, 8900, 10400, 12200, 14900, 19500, 25000~\AA). The standards were reduced identically, using the trace of the 27 February LS~I frames shifted by at most 3~pixels per order. We use the simple aperture sum, which scales with flux, rather than a profile-weighted sum.

We measured the resolution of each slit from isolated Ar lines in the extracted arc spectra (Gaussian fits, median per order, 16--45 lines per order). In the orders red-ward of $\approx$6250~\AA, which include H$\alpha$ and \ion{He}{1}~$\lambda$10830, the FWHM is 1.8~pixels ($\approx$100~\kms, $R\approx3000$) for the 0.5\arcsec\ slit and 3.4~pixels (170--190~\kms, $R\approx1700$) for the 1.0\arcsec\ slit; bluer than this the two slits give the same 1.5--1.7~pixels. The effective resolution of the 27 February data is therefore lower than the $R=2750$ of standard TANSPEC specifications \citep{ghosh2023pytanspec}.

\subsection{Flux calibration and telluric correction}\label{sec:cal}
For 27 February, we derived an order-by-order sensitivity curve by dividing the CALSPEC \citep{bohlin14} model of G191B2B, smoothed to $R=2750$, by the observed count rate and fitting a polynomial of degree 5 (degree 3 where more than 40\% of the order is masked) to the logarithm of the ratio through telluric-free pixels, with 3$\sigma$ clipping. The telluric transmission was obtained from HD~19439 (spectral type A4\,V; $V=6.5$): its calibrated spectrum was divided by a smooth pseudo-continuum (a polynomial of degree 4, or 2 where much of the order is masked, fitted to the logarithm outside the telluric windows and the stellar hydrogen lines), applied inside the windows only, and scaled to the airmass of the target as $T^{X_{\rm sci}/X_{\rm std}}$. The windows are 5860--5990, 6270--6300, 6860--7000, 7160--7340, 7590--7700, 8120--8420, 8900--9900, 10\,990--12\,050, 12\,600--12\,800, 13\,000--15\,150, 16\,800--20\,900, and 22\,800--28\,000~\AA; the regions 13\,000--15\,150, 17\,800--20\,900, and beyond 23\,700~\AA, and pixels with $T<0.25$, are blanked. Within the shaded telluric windows of Figure~\ref{fig:spec}, the correction is uncertain. On 12 February, the standard observations were not usable, so we use only continuum-normalized profiles and relative fluxes with the 27 February observation.

\subsection{Calibration Check with Literature}\label{sec:calq}
The calibrated 27 February spectrum can be compared with literature $RIJK$ photometry (taken at other epochs; remember the source is variable): the ratios of our flux to the photometric flux are 0.89 ($R$), 0.92 ($I$), 0.84 ($J$), and 0.79 ($K$). Fluxes in adjacent orders can be compared at seven of the nine junctions; six agree to within about 5\%, and the junction at 6250~\AA\ has an 10\% mismatch with corresponding photometric band value. The telluric standard itself comes out at 0.55 of its catalogue flux, probably because of its brightness profile and possible non-linearity; we use it only for the shape of the telluric absorption. We adopt a 10\% systematic uncertainty on absolute fluxes (a 7\% per-bin floor in the SED fit, Section~\ref{sec:sed}). The continuum level varied by factors of 1.4 (27 February) and 2.1 (12 February) between frames, which we attribute to seeing and slit losses.

\subsection{Wavelength scale and differences between the two nights}\label{sec:nights}
\emph{Absolute zero point.} We anchored the wavelength scale of each night to the Earth's atmosphere, which is fixed in the observer's frame, using an ESO SkyCalc model (air wavelengths, convolved to the fitted resolution). Two independent tracers are available in the extracted frames: the telluric absorption imprinted on the target spectrum, which follows the path of the stellar light, and the OH airglow in the sky spectrum, which follows the arc-lamp calibration. For each night, order and window we cross-correlated the high-pass-filtered data with the model over shifts of $\pm$120~\kms\ and widths of 80--260~\kms, frame by frame (Table~\ref{tab:zp}). Two results follow.

First, the pipeline wavelengths of both nights read redder than the air-wavelength model by $+35$ to $+110$~\kms\ redward of $\approx$9000~\AA\ (OH, median $+70$~\kms), and the median OH offsets of the two nights agree to within $\pm5$~\kms\ in every order. The offset is close to the $\approx+82$~\kms\ expected if the wavelengths were vacuum rather than air wavelengths, and the Ar lines tabulated in the arc templates redward of $\approx$9000~\AA\ (for example 9660.4, 9787.1, 10472.9, and 10676.5~\AA) are indeed the NIST vacuum wavelengths of lines whose air wavelengths are 9657.8, 9784.5, 10470.1, and 10673.6~\AA, whereas the optical lines we checked are tabulated in air. The pipeline wavelengths of the near-infrared orders, including that of \ion{He}{1}~$\lambda$10830, therefore appear to be vacuum wavelengths, and we correct each line by the offset measured in its own order. The scatter between windows in one order (up to $\pm$20~\kms) shows that the order-by-order dispersion solutions are accurate to $\approx$20~\kms. The OH airglow also shows that the 6-day-old arcs of 27 February are not the cause of the difference between the nights that we find in the stellar light.

Second, the telluric lines in the target spectra give the same sign of offset but differ between the nights: the 12 February spectra read redder than those of 27 February by $+24$, $+23$, $+24$, and $+15$~\kms\ at 13\,800, 11\,300, 9500, and 8300~\AA, with a statistical error of 1--4~\kms, and by $+49\pm5$~\kms\ at 6900~\AA\ in the O$_2$ B band, in the order of H$\alpha$ (two weaker windows at 7165--7700~\AA\ give $+20$ and $+41$~\kms, so we adopt $+49\pm15$~\kms). Because the sky lines of the two nights agree, the difference arises in the stellar light and not in the arc calibration, and it corresponds to a displacement of the star in the dispersion direction of 0.4--0.9~pixel (0.1--0.2\arcsec) relative to the slit center; we did not verify this. The relative shift is therefore order dependent, and we apply $-49$~\kms\ to the 12 February H$\alpha$ region and $-23$~\kms\ to the \ion{He}{1}~$\lambda$10830 region (not the single $-28$~\kms\ that the three infrared windows had suggested). Peak separations do not depend on the shift.

\begin{table}[tbp]
\centering
\caption{Offset of the pipeline wavelength scale from an air-wavelength sky model (km~s$^{-1}$; positive: pipeline wavelengths too red). \label{tab:zp}}
\footnotesize
\fitwidth{%
\begin{tabular}{lcccc}
\toprule
Window (\AA) & Order & 27 Feb & 12 Feb & 12 Feb $-$ 27 Feb \\
\midrule
\multicolumn{5}{l}{\textit{Telluric absorption in the target spectra (stellar light path)}} \\
13400--14200 & 3 & $+72\pm8$ & $+96\pm4$ & $+24\pm4$\textsuperscript{a} \\
11100--11500 & 4 & $+72\pm4$ & $+94\pm3$ & $+23\pm1$ \\
9300--9700 & 5 & $+55\pm4$ & $+78\pm4$ & $+24\pm2$ \\
8150--8400 & 6 & $+95\pm7$ & $+109\pm6$ & $+15\pm3$ \\
6865--6960 & 8 & $+45\pm14$ & $+94\pm11$ & $+49\pm5$ \\
7165--7335 & 7 & $+65\pm9$ & $+84\pm10$ & $+20\pm4$\textsuperscript{a} \\
7590--7700 & 7 & $+61\pm9$ & $+102\pm3$ & $+41\pm2$\textsuperscript{a} \\
\multicolumn{5}{l}{\textit{OH airglow in the sky spectra (arc-lamp scale); median and range of windows}} \\
all (median) & 2 & $+82$ (+71 to +93) & $+77$ (+66 to +88) & $-5$ \\
all (median) & 3 & $+56$ (+52 to +60) & $+54$ (+49 to +58) & $-2$ \\
all (median) & 4 & $+80$ (+65 to +97) & $+81$ (+69 to +83) & $+0$ \\
all (median) & 5 & $+54$ (+45 to +63) & $+50$ (+35 to +65) & $-4$ \\
all (median) & 6 & $+96$ (+86 to +107) & $+94$ (+83 to +105) & $-3$ \\
\bottomrule
\end{tabular}}
\par\smallskip
\begin{minipage}{0.96\linewidth}\footnotesize
\textit{Note.} Model: ESO SkyCalc (air wavelengths), convolved to the fitted resolution; per-window median and scatter over the 22 (27 Feb) and 8 (12 Feb) frames. The last column error combines the two nights. Orders are numbered 1--10 from the reddest.\par
\textsuperscript{a} Lower-quality match (peak correlation $<0.6$ in at least one night).\par
\end{minipage}
\end{table}

\emph{Absolute velocities.} The telluric offsets of the target light, which include any displacement of the star in the slit, give for 27 February $+45\pm20$~\kms\ in the order of H$\alpha$ (O$_2$ B band) and $+72\pm4$~\kms\ for \ion{He}{1}~$\lambda$10830 (water band at 11\,100--11\,500~\AA; the OH airglow of the same order gives $+80$~\kms). Subtracting these and the heliocentric correction of $-22$~\kms\ (computed for the dates and site) converts velocities in the 27 February pipeline frame to heliocentric velocities with an uncertainty of about 20--25~\kms. All velocities quoted below are in the 27 February pipeline frame unless stated, and heliocentric where we compare with the literature.

\emph{Resolution.} Cross-correlating the high-pass-filtered spectra in three orders (9300--9700, 11\,100--11\,500, and 13\,400--14\,000~\AA) shows that the 12 February spectra are sharper: smoothing them with a Gaussian kernel of FWHM 142, 133, and 131~\kms, respectively (for each order), reproduces the resolution of 27 February (correlation coefficients 0.95, 0.97, and 0.72). The arc-lamp widths of Section~\ref{sec:red} independently imply kernels of 170, 135, and 159~\kms\ in the same orders and 140~\kms\ in the order containing H$\alpha$, consistent within $\approx$30~\kms. Orders without clean telluric lines gave no reliable result. Where profiles are compared we smooth the 12 February spectra with a 135~\kms\ kernel.

\section{Results}\label{sec:res}

\subsection{The spectrum and detected lines}\label{sec:lines}
\begin{figure*}
\centering
\includegraphics[width=\textwidth]{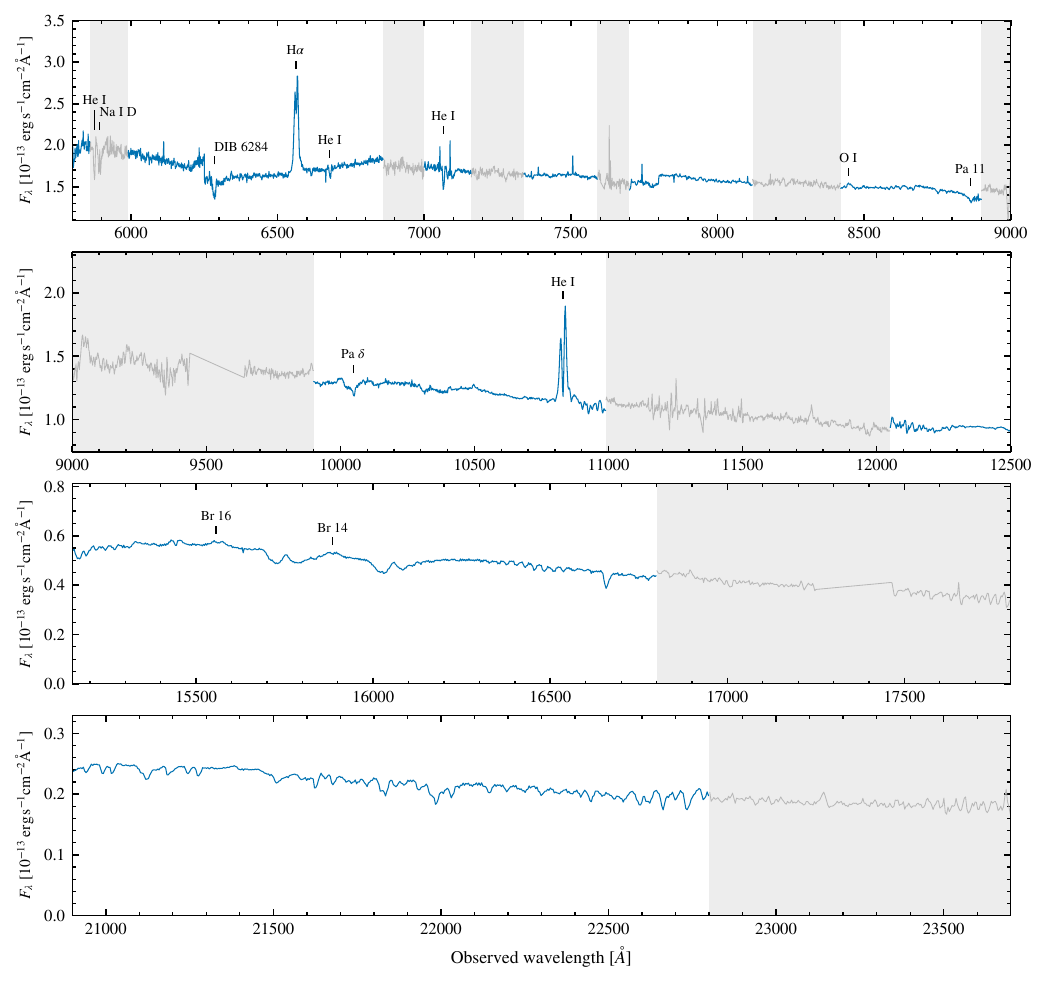}
\caption{Flux-calibrated, telluric-corrected DOT/TANSPEC spectrum of LS~I~+61~303 on 2026 February 27 (22 frames, 2053~s). Shaded bands are the telluric windows, in which the correction is uncertain (the data are shown in grey); regions with no usable flux are left blank. Ripples in the $K$ band outside the windows may be residual telluric absorption. Emission: H$\alpha$, \ion{He}{1}~$\lambda$10830, and weak Br\,14/16 and \ion{O}{1}; absorption: \ion{He}{1} $\lambda\lambda$5876, 6678, 7065, Pa\,$\delta$, Pa\,11, interstellar \ion{Na}{1}~D, and the 6284~\AA\ diffuse interstellar band.}\label{fig:spec}
\end{figure*}

Figure~\ref{fig:spec} shows the 27 February spectrum. The strongest features are the double-peaked H$\alpha$ and \ion{He}{1}~$\lambda$10830 emission lines; weaker emission is detected in \ion{O}{1}~$\lambda$8446 and in the Brackett lines (Br\,14, 16, and 17). The optical \ion{He}{1} lines $\lambda\lambda$5876, 6678, and 7065, \ion{H}{1} Pa\,$\delta$ and Pa\,11, and \ion{He}{1}~$\lambda$10031 appear in absorption, as expected for a B0\,V photosphere. Interstellar \ion{Na}{1}~D and the diffuse interstellar bands at 5780 and 6284~\AA\ are present. A blind line search recovers H$\alpha$, \ion{He}{1}~$\lambda$10830, Pa\,$\delta$, \ion{He}{1}~$\lambda$7065, and the 6284~\AA\ interstellar band on both nights. It uses a running-median continuum (150 pixels), the residual smoothed over 3 pixels and divided by a local median-absolute-deviation noise (200 pixels), and accepts regions with $|{\rm S/N}|>2.5$ over at least 3 pixels, a peak above 4.5, and a width of at least 1.8~\AA, excluding the telluric windows, the order junctions, and gaps. The weaker lines in Table~\ref{tab:lines} were measured at their laboratory positions, with $3\sigma$ upper limits where no line is detected. The only other features seen on both nights are unidentified dips in the $H$ and $K$ bands (near 16\,030, 16\,080, 16\,660, and 21\,990~\AA), which we do not interpret because they may be calibration or telluric residuals. The H$\alpha$ equivalent width depends on the continuum definition at the $\pm1$~\AA\ level; the values $-10.9$ to $-12.2$~\AA\ on 27 February and $-11.4$ to $-11.8$~\AA\ on 12 February are consistent with each other and with the long-term mean of \citet{grundstrom07}, so the H$\alpha$ equivalent width is typical on both nights. The \ion{He}{1}~$\lambda$10830 equivalent width depends on the continuum in the same way: the targeted measurement of Table~\ref{tab:lines} gives $-12.1$ and $-13.6$~\AA\ (27 and 12 February), and a linear continuum fitted to the two sides of the line gives $-14.1$ and $-15.4$~\AA, which is the range quoted in the abstract. On 27 February the observed H$\alpha$ flux is $1.9\times10^{-12}$~erg~s$^{-1}$~cm$^{-2}$ ($1.7\times10^{-11}$ after de-reddening with $E(B-V)=0.95$), and the observed \ion{He}{1}~$\lambda$10830 flux is $1.6\times10^{-12}$~erg~s$^{-1}$~cm$^{-2}$; the de-reddened ratio of the two is 0.24.

\begin{table*}[tbp]
\centering
\caption{Line measurements. \label{tab:lines}}
\footnotesize
\fitwidth{%
\begin{tabular}{lcccc}
\toprule
Line & $\lambda_{\rm air}$ & EW, 27 Feb & EW, 12 Feb & $F_{\rm line}$, 27 Feb\textsuperscript{b} \\
 & (\AA) & (\AA) & (\AA) & ($10^{-14}$ erg s$^{-1}$ cm$^{-2}$) \\
\midrule
H$\alpha$ & 6562.8 & $-10.87\pm0.25$ & $-11.40\pm0.44$ & $188.2\pm3.4$ \\
He\,{\sc i} & 10830.3 & $-12.12\pm0.46$ & $-13.62\pm0.43$ & $160.3\pm3.9$ \\
O\,{\sc i} & 8446.4 & $-0.23\pm0.06$ & $<0.30$ & $4.2\pm0.6$ \\
Br\,14 & 15885.0 & $-0.87\pm0.25$ & $-1.00\pm0.24$ & $2.1\pm0.4$ \\
Br\,16 & 15556.0 & $-0.63\pm0.13$ & $-0.59\pm0.12$ & $2.1\pm0.1$ \\
Br\,17 & 15439.0 & $-0.31\pm0.09$ & $-0.74\pm0.15$ & $0.4\pm0.3$ \\
Br$\gamma$ & 21655.0 & $<1.02$ & $<0.99$ & \ldots \\
Pa$\gamma$ & 10938.1 & $<0.90$ & $<0.69$ & \ldots \\
Pa$\delta$ & 10049.4 & $1.10\pm0.17$ & $1.09\pm0.25$ & \ldots \\
Pa\,11 & 8862.8 & $0.54\pm0.09$ & $0.50\pm0.14$ & \ldots \\
He\,{\sc i} & 10031.0 & $0.74\pm0.17$ & $0.71\pm0.19$ & \ldots \\
He\,{\sc i} & 6678.2 & $0.46\pm0.07$ & $<0.45$ & \ldots \\
He\,{\sc i} & 7065.2 & $0.76\pm0.11$ & $1.06\pm0.22$ & \ldots \\
Ca\,{\sc ii} & 8542.1 & $<0.09$ & $<0.30$ & \ldots \\
DIB & 6283.9 & $1.62\pm0.24$ & $1.80\pm0.34$ & \ldots \\
DIB & 5780.5 & $1.51\pm0.30$ & $<2.13$ & \ldots \\
Na\,{\sc i} D2 (ISM) & 5889.95 & $0.64\pm0.06$ & $0.32\pm0.22$ & \ldots \\
Na\,{\sc i} D1 (ISM) & 5895.92 & $0.49\pm0.04$ & $0.79\pm0.18$ & \ldots \\
\bottomrule
\end{tabular}}
\par\smallskip
\begin{minipage}{0.96\linewidth}\footnotesize
\textit{Note.} EW $<0$ denotes emission and EW $>0$ absorption. Errors are statistical (bootstrap or frame scatter); entries with ``$<$'' are $3\sigma$ upper limits on $|{\rm EW}|$; \ldots\ = not measured or inside a telluric window. The H$\alpha$ EW depends on the continuum definition at the $\pm1$~\AA\ level ($-10.9$ to $-12.2$~\AA\ over the methods tried). He\,{\sc i} $\lambda10830$ is emission with a central absorption notch; with a linear two-sided continuum its EW is $-14.1$ and $-15.4$~\AA\ (27 and 12 February; Section~\ref{sec:lines}). The Na\,{\sc i} D measurements on 12 February are low in signal-to-noise (the D2/D1 ratio is unphysical there).\par
\textsuperscript{a} Targeted measurement at the laboratory position with a local running-median continuum.\par
\textsuperscript{b} Observed (not de-reddened) flux; errors combine frame scatter and continuum placement; add a $\sim$10\% calibration systematic. No absolute scale is available for 12 Feb.\par
\end{minipage}
\end{table*}

\subsection{Line profiles and disk kinematics}\label{sec:kin}
\begin{figure*}
\centering
\includegraphics[width=\textwidth]{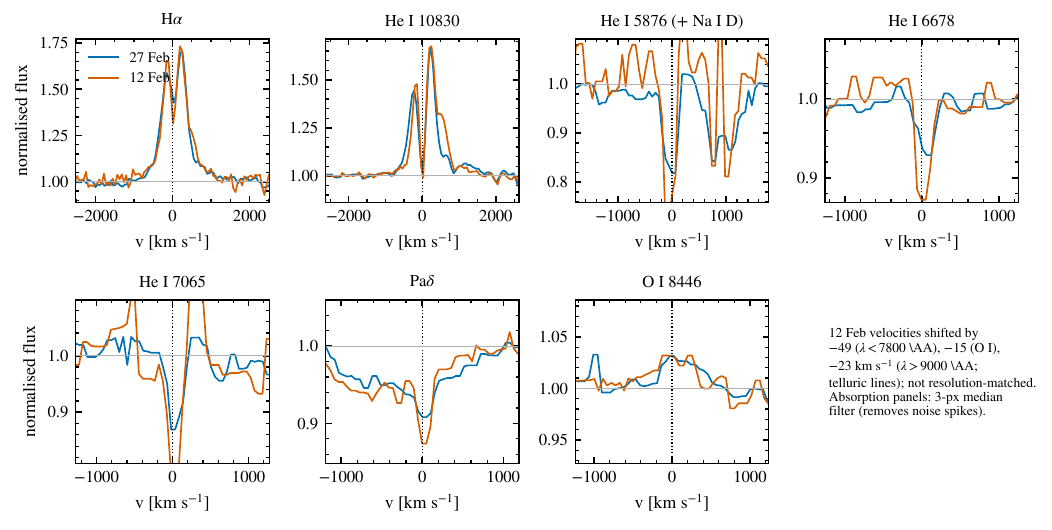}
\caption{Continuum-normalized line profiles on 2026 February 27 (blue; $\phi_{\rm TG}=0.25$) and February 12 (orange; $\phi_{\rm TG}=0.68$) on a velocity axis (air rest wavelengths). The 12 February wavelengths are shifted by $-49$~\kms\ ($\lambda<7800$~\AA), $-15$~\kms\ (\ion{O}{1}), and $-23$~\kms\ ($\lambda>9000$~\AA) using telluric lines (Section~\ref{sec:nights}); the nights are not resolution-matched here, and the 12 February profiles are sharper. Velocities are in the 27 February pipeline frame, which reads redder than the true topocentric frame by $\approx+45$~\kms\ at H$\alpha$ and $\approx+72$~\kms\ at \ion{He}{1}~$\lambda$10830 (Table~\ref{tab:zp}); the heliocentric correction is $-22$~\kms. Absorption-line panels are median filtered over 3 pixels. The \ion{He}{1}~5876 panel also shows interstellar \ion{Na}{1}~D at $+770$ and $+1070$~\kms.}\label{fig:prof}
\end{figure*}

Figure~\ref{fig:prof} compares continuum-normalized line profiles on the two nights. Peak separations were measured in two ways to avoid the pixel scale bias of the stacked spectra ($\approx$58~\kms\ at H$\alpha$): by fitting a three-component model (two emission Gaussians and a central absorption Gaussian) and taking the separation of the model peaks, and by fitting a parabola through $\pm30$~\kms\ around each observed peak (Table~\ref{tab:kin}). For H$\alpha$ we find $\Delta V=365\pm3$ (model) and $366\pm11$~\kms\ (parabola) on 27 February, and $314\pm9$ and $341\pm14$~\kms\ on 12 February; for \ion{He}{1}~$\lambda$10830 the values are $440\pm1$ and $457\pm1$~\kms\ on 27 February and $391\pm1$ and $398\pm8$~\kms\ on 12 February. The two estimators differ by up to 27~\kms, far more than the quoted fit errors of $\pm1$~\kms, so the spread between estimators is the more realistic uncertainty. The separations are 7--14\% (H$\alpha$) and 11--13\% (\ion{He}{1}) smaller on 12 February. The difference is not caused by the wavelength-scale offset, which does not change a separation, and it persists after smoothing the 12 February profiles to the 27 February resolution ($319\pm11$ and $349\pm5$~\kms\ for H$\alpha$; $415\pm1$ and $418\pm1$~\kms\ for \ion{He}{1}). We cannot say whether it is real (for example, a change in the radial extent of the line-forming gas between the phases) or whether it is produced by the extra red emission of Section~\ref{sec:redshoulder}, which can distort the apparent red peak. Removing the fitted red component from the 12 February profile would raise the H$\alpha$ separation toward the 27 February value, but that component is itself defined by the difference between the nights, so this test is circular and we do not use it. V/R is 0.85 and 0.95 for H$\alpha$ and 0.71 and 0.79 for \ion{He}{1}~$\lambda$10830 (27 and 12 February). The ratio $\Delta V(\ion{He}{1}\,10830)/\Delta V({\rm H}\alpha)$ is $1.23\pm0.05$ (mean and scatter over the two estimators, the two nights and the matched 12 February profiles), similar to the 1.30 found between H$\beta$ and H$\alpha$ by \citet{zamanov16} for this star. We read this as indicating that \ion{He}{1}~$\lambda$10830 may form in a more compact region than H$\alpha$, but \ion{He}{1}~$\lambda$10830 is a metastable, optically thick line with a central absorption zone, which by itself pushes the two peaks apart, so the ratio is not a pure radius ratio.

\emph{Disk radius.} If the peaks arise at the outer edge of a Keplerian disk seen at inclination $i$, then $\Delta V/2=(GM/R_{\rm d})^{1/2}\sin i$, that is
\begin{equation}
 R_{\rm d}=\frac{GM\sin^2 i}{(\Delta V/2)^2}.
\end{equation}
For $M=12.5$~\Msun\ and $\Delta V=365$~\kms\ this is $R_{\rm d}\approx72\sin^2 i$~\Rsun, and it scales as $M/\Delta V^2$.
The radius depends on the unknown inclination. For $M=12.5$~\Msun\ and the 27 February H$\alpha$ separation, $i=25^\circ$, $36^\circ$, $45^\circ$, and $60^\circ$ give $R_{\rm d}=13$, 25, 36, and 54~\Rsun\ (16, 31, 45, and 67~\Rsun\ for the 12 February separation); a mass of 10--15~\Msun\ changes this by $\pm20$\%. The range $25^\circ\lesssim i\lesssim60^\circ$ is that for which \citet{casares05} find a neutron star for a 10--15~\Msun\ Be star. The customary form of this relation \citep[e.g.,][]{zamanov16} replaces the inclination by the projected rotational velocity, $R_{\rm d}/R_\star=(2v\sin i/\Delta V)^2$, which is equivalent only if the star rotates at the critical velocity $v_{\rm crit}=(GM/R_\star)^{1/2}$ (597~\kms\ for 12.5~\Msun\ and 6.7~\Rsun) and if the profile is dominated by kinematics, as \citet{zamanov16} state. With $v\sin i=349\pm6$~\kms, which \citet{zamanov16} adopt from \citet{hutchings81} and Zamanov et al.\ (2013), and is the only one of the published values for which $2v\sin i$ exceeds the observed H$\alpha$ separation of 365~\kms, this gives $R_{\rm d}=3.6\,R_\star$ (24~\Rsun) on 27 February and $4.5\,R_\star$ (30~\Rsun) on 12 February for H$\alpha$, and $2.4$ and $3.1\,R_\star$ (16 and 21~\Rsun) for \ion{He}{1}~$\lambda$10830, and corresponds to $i=36^\circ$ for a critically rotating star. These values are not independent of the assumption: \citet{casares05} measured $v\sin i\simeq113$~\kms\ for the same star, three times lower than the value of \citet{hutchings81}, and a value of 104~\kms\ was obtained by \citet{grundstrom07} (as quoted by \citet{mcswain10}). Such low values are incompatible with critical rotation, because the observed separation of 365~\kms\ would then exceed the maximum $2v\sin i\approx226$~\kms\ for any disk larger than the star, and they imply a star rotating well below critical at any plausible inclination; the observed separation itself requires only $i\gtrsim18^\circ$ for $R_{\rm d}\geq R_\star$. We therefore quote the Keplerian radius as a function of inclination, $R_{\rm d}\approx13$--54~\Rsun\ for $i=25^\circ$--$60^\circ$ on 27 February, and use the critical-rotation values of Table~\ref{tab:kin} (24 and 30~\Rsun) only as one point in this range. Critical rotation is an assumption, not a result: a rapid rotator is oblate and gravity darkened, so a measured $v\sin i$ depends on the line used and on how the gravity-darkened surface is modeled, and the equatorial velocity may well be below critical. A sub-critical star would require a higher inclination for the same $v\sin i$, but none of our conclusions rely on this assumption, because the inclination-dependent radius above is independent of $v\sin i$ and the adopted $v\sin i=349$~\kms\ is used only to illustrate one case. Disk radii inferred from the H$\alpha$ equivalent width are larger: the calibration of \citet{grundstrom07} gives $R_{\rm d}/R_\star=4.6$--5.5 (31--37~\Rsun) for $\mathrm{EW}=-11.7$~\AA, and the relation of \citet{zamanov16} gives 48--54~\Rsun\ for $\mathrm{EW}=-10.9$ to $-12.2$~\AA, with a formal uncertainty of $\pm25\%$ ($\pm12$~\Rsun) from the fitted parameters of that relation alone (slope $0.592\pm0.030$, intercept $0.165\pm0.036$, $\epsilon=0.9\pm0.1$); the intrinsic scatter of its calibration sample is not given and would add to this. The kinematic and equivalent-width estimates therefore overlap only for $i\gtrsim40^\circ$, and the disk size is not fixed by these data (Section~\ref{sec:truncation}).

\begin{table*}[tbp]
\centering
\caption{Emission-line peak separations and disk radii. \label{tab:kin}}
\footnotesize
\fitwidth{%
\begin{tabular}{llcccccc}
\toprule
Line & Night & $\Delta V$ (model)\textsuperscript{a} & $\Delta V$ (parabola)\textsuperscript{b} & V/R\textsuperscript{a} & EW\textsuperscript{c} & $R_{\rm d}/R_\star$\textsuperscript{d} & $R_{\rm d}$ \\
 &  & (km s$^{-1}$) & (km s$^{-1}$) &  & (\AA) &  & (R$_\odot$) \\
\midrule
H$\alpha$ & 27 Feb & $365\pm3$ & $366\pm11$ & 0.85 & $-10.87\pm0.25$ & 3.6 (3.4--3.9) & 24 (23--26) \\
H$\alpha$ & 12 Feb & $314\pm9$ & $341\pm14$ & 0.95 & $-11.40\pm0.44$ & 4.5 (4.2--4.9) & 30 (28--33) \\
He\,{\sc i} 10830 & 27 Feb & $440\pm1$ & $457\pm1$ & 0.71 & $-12.12\pm0.46$ & 2.4 (2.3--2.5) & 16 (16--17) \\
He\,{\sc i} 10830 & 12 Feb & $391\pm1$ & $398\pm8$ & 0.79 & $-13.62\pm0.43$ & 3.1 (3.0--3.3) & 21 (20--22) \\
\bottomrule
\end{tabular}}
\par\smallskip
\begin{minipage}{0.96\linewidth}\footnotesize
\textit{Note.} Peak separations are not affected by the 12 February wavelength offset. The two nights differ in resolution (Section~\ref{sec:nights}); smoothing the 12 February stack to the 27 February resolution gives $\Delta V$(model) $=322$ (H$\alpha$) and $415$ km s$^{-1}$ (\ion{He}{1}) and $\Delta V$(parabola) $=349$ and $418$ km s$^{-1}$; after also subtracting the fitted red Gaussian of Section~\ref{sec:redshoulder} they become $348\pm6$ and $348\pm5$ (H$\alpha$) and $408\pm3$ and $414\pm1$ km s$^{-1}$ (\ion{He}{1}), i.e.\ part of the H$\alpha$ difference, but none of the \ion{He}{1} difference, is removed. Errors are bootstrap errors over frames; the difference between the two estimators (up to 17 km s$^{-1}$) is a model-dependence systematic and is included in the ranges of $R_{\rm d}/R_\star$.\par
\textsuperscript{a} Three-component model (two emission Gaussians plus a central absorption Gaussian) fitted to the continuum-normalized stack over $|v|<900$ km s$^{-1}$; $\Delta V$ is the separation of the model peaks; errors are bootstrap over frames.\par
\textsuperscript{b} Parabola through $\pm30$ km s$^{-1}$ around each observed peak.\par
\textsuperscript{c} Targeted measurement of Table~\ref{tab:lines}.\par
\textsuperscript{d} Assuming a critically rotating star, $R_{\rm d}/R_\star=(2\,v\sin i/\Delta V)^2$ with $v\sin i=349$ km s$^{-1}$, $R_\star=6.7$ R$_\odot$ (Table~\ref{tab:lit}), using the mean of the two estimators; the range spans their difference and the bootstrap error.\par
\end{minipage}
\end{table*}

\subsection{Spectral energy distribution}\label{sec:sed}
We fit the 27 February spectrum, binned in log wavelength on pixels free of lines and telluric absorption, with a Castelli--Kurucz photosphere \citep{ck04} at $T_{\rm eff}=30\,000$~K and $\log g=4$, reddened with the \citet{ccm89} law. The bins carry a 7\% systematic floor (Section~\ref{sec:calq}), which is conservative: the best disk-excess fit has $\chi^2=11$ for 40 degrees of freedom, so the floor is about twice too large, and a 3\% floor gives $\chi^2/{\rm dof}\approx1.5$. We consider two models: a photosphere only, and a photosphere plus an empirical disk excess $F_\lambda=A_d\,10^{-13}(\lambda/1\,\mu{\rm m})^{q-2}$ with the same reddening. The default priors, from independent data (Table~\ref{tab:lit}), are on the reddening, the stellar radius and the distance.

\emph{Photosphere only.} With $R_V=3.1$ the photosphere-only fit has $\chi^2=65$ for 43 degrees of freedom ($p\approx0.02$) and requires $E(B-V)=1.25$ and $R_\star=12.7$~\Rsun\ at 2.55~kpc: the reddening is above all published values (0.65--0.93; \citealt{zamanov16} and references therein) and the radius is nearly twice the spectral-type value of $6.7\pm0.9$~\Rsun. Because that comparison depends on the assumed extinction law and on the relative calibration across the spectrum, we repeated it with $R_V$ free (2--5), with a free multiplicative calibration slope (prior $0\pm10$\%), and with both (Table~\ref{tab:robust}). Freeing $R_V$ improves the fit to $\chi^2=19$ for 42 degrees of freedom, but only by driving $R_V$ to the upper limit of the allowed range ($R_V=5.0$, $E(B-V)=0.76$), and the stellar radius remains 12--14~\Rsun\ in every variant. Fixing $R_\star=6.7$~\Rsun, the photosphere-only fits fail catastrophically ($\chi^2>1100$, even with $R_V$ and the calibration slope free). The failure is therefore one of flux level, not only of shape, and it is the robust result: for the adopted radius and distance (the flux scales as $R_\star^2/d^2$) a reddened B0\,V photosphere falls well short of the observed flux. Reconciling it without an additional component would require a radius about twice the spectral-type value or a distance of about 1.3~kpc, which is excluded by the parallax. We do not claim more than this: the SED shape alone, with $R_V$ free, does not discriminate between the models (the Bayesian information criteria of the photosphere-only fit with free $R_V$ and of the default disk model are 30.3 and 30.4 for the 7\% floor).

\begin{figure*}
\centering
\includegraphics[width=\textwidth]{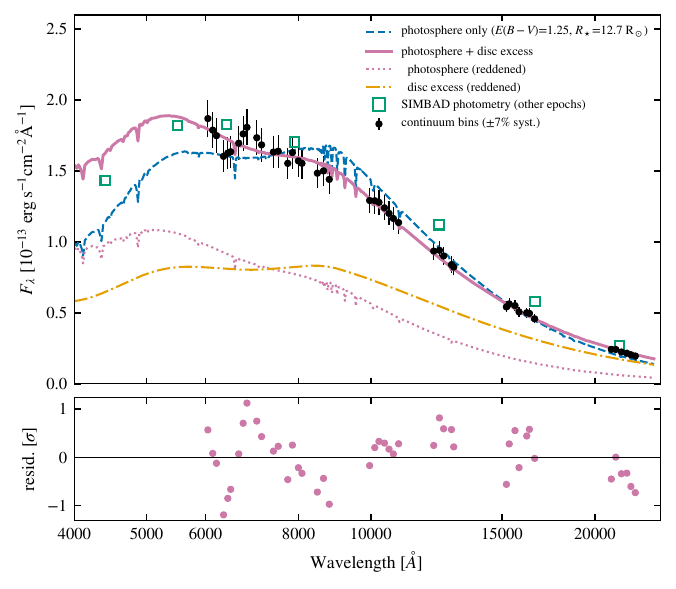}
\caption{Spectral energy distribution on 2026 February 27. Black: line-free, telluric-free continuum bins with a 7\% systematic floor. Dashed blue: photosphere only with $R_V=3.1$ (requires $E(B-V)=1.25$, $R_\star=12.7$~\Rsun; with $R_\star=6.7$~\Rsun\ fixed the fit fails at the flux level, Table~\ref{tab:robust}). Pink: photosphere plus a reddened disk excess (dotted: photosphere; dash-dotted: excess) with the default priors. Squares: literature photometry at other epochs. Residuals are for the pink model.}\label{fig:sed}
\end{figure*}

\emph{With a disk excess.} With the default priors the fit is good ($\chi^2=11$ for 40 degrees of freedom; Figure~\ref{fig:sed}) and returns $E(B-V)=0.95^{+0.04}_{-0.03}$, with the disk supplying $44^{+9}_{-10}$\% of the continuum in $V$ and $74^{+6}_{-7}$\% in $K$ (Table~\ref{tab:sed}). The sampler (an affine-invariant ensemble sampler) is converged, with $\hat R\leq1.013$ between independent runs. \emph{The stellar radius and distance are not measured by these data:} the posteriors, $R_\star=6.7\pm0.8$~\Rsun\ and $d=2.55\pm0.19$~kpc, reproduce their priors ($6.7\pm0.9$~\Rsun, $2.55\pm0.20$~kpc), and only the reddening moves (from the prior $0.84\pm0.08$ to $0.95$). Because the Rayleigh--Jeans tail of a hot star is nearly a power law, the SED alone cannot separate the reddening, stellar radius, and disk excess; in effect the disk fraction is the observed flux minus the flux of a star of the prior radius and distance. The excess slope sits at the lower edge of its allowed range ($q\geq-1$) for 47\% of the samples, so the excess is empirical and is not used to infer disk properties. We therefore report the range over variants rather than a single value (Tables~\ref{tab:sed} and \ref{tab:robust}): with the prior scenarios of Table~\ref{tab:sed} the $V$-band disk fraction is 0.33--0.44 and the $K$-band fraction 0.67--0.75; freeing $R_V$ lowers them to $0.37\pm0.11$ and $0.68\pm0.10$ with $R_V=3.4^{+0.3}_{-0.3}$ and $E(B-V)=0.89\pm0.06$; freeing both $R_V$ and a calibration slope gives $0.40\pm0.11$ and $0.71\pm0.09$ (a free slope alone changes nothing: $0.44$ and $0.75$); and with a 3\% error floor $0.35\pm0.10$ and $0.65\pm0.10$. Across all variants the disk fraction is thus 0.33--0.44 in $V$ and 0.65--0.75 in $K$, and the reddening is 0.88--0.98, somewhat above the interstellar-line value of $0.84\pm0.08$ used as the prior. The posterior distributions of the default case are shown in Figure~\ref{fig:post}. The optical disk fraction is comparable to the $\approx$35\% quoted by \citet{grundstrom07}, who attribute it to \citet{casares05}.

\emph{Dependence on the stellar radius.} The fit quality is nearly independent of the assumed radius over a wide range, so the data do not measure it, while the disk fraction is controlled by it (Figure~\ref{fig:rad}). With the distance fixed at 2.55~kpc and the reddening prior retained, the fit has $\chi^2=11$--14 for $R_\star=4$--10~\Rsun, and the $V$-band disk fraction falls from 0.75 ($R_\star=4$~\Rsun) through 0.45 (6.7~\Rsun), 0.34 (7.5~\Rsun), and 0.22 (8.5~\Rsun) to 0.07 (10~\Rsun) and zero by 12~\Rsun, while the $K$-band fraction falls from 0.91 through 0.74, 0.68, and 0.59 to 0.44 (10~\Rsun) and 0.33 (11~\Rsun). Because the flux scales as $(R_\star/d)^2$, a different distance corresponds to rescaling $R_\star$ by $d/2.55$~kpc. The disk fractions quoted above therefore hold for the spectral-type radius: a star 27\% larger (8.5~\Rsun, about $2\sigma$ above the adopted value) halves the $V$-band disk fraction, whereas a near-infrared excess ($f_K\gtrsim0.3$) persists up to $R_\star\approx11$~\Rsun.

\emph{Dependence on the photospheric model.} All fits above use one spherical atmosphere at $T_{\rm eff}=30\,000$~K and $\log g=4$, whereas a star with $v\sin i$ of several hundred \kms\ is oblate and gravity darkened, so that no single $T_{\rm eff}$ and $\log g$ describe it. We therefore repeated the fits for $T_{\rm eff}=24\,000$--34\,000~K and $\log g=3.5$--4.5, and for an equal-area mixture of a hot, high-gravity and a cool, low-gravity atmosphere as a crude gravity-darkening proxy (Table~\ref{tab:teff}). The photosphere-only fit needs $R_\star=11$--15~\Rsun\ in every case (hotter atmospheres need smaller radii) and fails by $\chi^2>1300$ when $R_\star=6.7$~\Rsun\ is imposed, so the flux deficit of the adopted star does not depend on the choice of atmosphere. The disk fraction does: relative to the 30\,000~K best fit ($f_V=0.51$, $f_K=0.77$) it changes by $+0.09$ and $+0.03$ at 24\,000~K and by $-0.07$ and $-0.04$ at 34\,000~K, and the gravity-darkening proxy gives $0.53$ and $0.78$. The temperature adds an uncertainty of about $\pm0.08$ in $f_V$ and $\pm0.04$ in $f_K$ to the ranges quoted above.

\emph{Absolute-magnitude check.} With $V=10.75$ (the photometry of Figure~\ref{fig:sed}, taken at another epoch) and a distance modulus of 12.03 at 2.55~kpc, the total absolute magnitude of the system is $M_V=-3.9$, $-4.0$, and $-4.2$ for $E(B-V)=0.84$, 0.88, and 0.95 ($R_V=3.1$). The mean dwarf calibration of \citet{pecaut13} (online table, version 2022) gives $M_V=-3.90$ and $R=7.2$~\Rsun\ for B0\,V, and $-3.50$ and 6.5~\Rsun\ for B0.5\,V. At $E(B-V)=0.84$ the whole system is therefore as bright as a single B0\,V star, so a disk supplying 44\% of $V$ would leave a star fainter than B0.5\,V ($M_V\approx-3.2$); at the fitted $E(B-V)=0.95$ the star alone has $M_V\approx-3.6$, between B0.5\,V and B0\,V. The decomposition of Table~\ref{tab:sed} is thus consistent with the calibrations only for the higher reddening that the fit prefers, and the tension between the reddening of 0.84$\pm$0.08 and 0.95 enters the disk fraction directly. The Gaia EDR3 astrometry of the source is well behaved (parallax $0.378\pm0.013$~mas, RUWE 0.93; \citealt{gaia21}), so we do not suspect the distance of causing the deficit.

Two quantities follow from the default decomposition. With the fitted disk fraction at 6563~\AA\ (0.5), the H$\alpha$ equivalent width referred to the stellar photosphere alone is about $-22$~\AA\ ($-27$ to $-18$), roughly twice the observed value. The H$\alpha$ luminosity is $\approx3.4$~L$_\odot$ (2.9--4.0) at $d=2.55$~kpc. Finally, an optically thick isothermal disk at 18\,000--24\,000~K seen at $i=30^\circ$--$60^\circ$ would need $R\approx27$--45~\Rsun\ to supply the $V$-band excess but only 14--22~\Rsun\ for the $K$-band excess, so a single isothermal disk does not reproduce the excess; this is an order-of-magnitude check, not a disk model.

\begin{table*}[tbp]
\centering
\caption{SED fit of the 27 Feb spectrum (Castell\'i--Kurucz $T_{\rm eff}=30\,000$ K, $\log g=4$ photosphere plus reddened power-law disk excess). \label{tab:sed}}
\footnotesize
\fitwidth{%
\begin{tabular}{lcccccccc}
\toprule
Prior scenario\textsuperscript{a} & $R_\star$ & $E(B-V)$ & $A_d$\textsuperscript{c} & $q$\textsuperscript{d} & $f_{\rm disk}(V)$ & $f_{\rm disk}(K)$ & $\chi^2$/dof \\
 & (R$_\odot$) & (mag) &  &  &  &  & \\
\midrule
A: default priors & $6.70^{+0.84}_{-0.77}$ & $0.95^{+0.03}_{-0.04}$ & $2.20^{+0.26}_{-0.38}$ & $-0.89^{+0.13}_{-0.08}$ & $0.44^{+0.09}_{-0.12}$ & $0.74^{+0.05}_{-0.08}$ & 13.6/43 \\
B: $d=2.0\pm0.2$ kpc & $6.16^{+0.77}_{-0.73}$ & $0.98^{+0.03}_{-0.04}$ & $1.87^{+0.34}_{-0.34}$ & $-0.83^{+0.18}_{-0.11}$ & $0.33^{+0.11}_{-0.10}$ & $0.67^{+0.07}_{-0.07}$ & 15.3/43 \\
C: $E(B-V)=0.65\pm0.25$ & $7.00^{+0.84}_{-0.91}$ & $0.97^{+0.04}_{-0.04}$ & $2.11^{+0.33}_{-0.45}$ & $-0.89^{+0.13}_{-0.09}$ & $0.41^{+0.11}_{-0.13}$ & $0.72^{+0.07}_{-0.10}$ & 12.8/43 \\
D: $E(B-V)=0.93\pm0.10$ & $6.99^{+0.72}_{-0.75}$ & $0.97^{+0.03}_{-0.03}$ & $2.10^{+0.27}_{-0.30}$ & $-0.90^{+0.12}_{-0.07}$ & $0.40^{+0.09}_{-0.09}$ & $0.71^{+0.06}_{-0.06}$ & 11.3/43 \\
E: no $R_\star$ prior & $6.76^{+1.56}_{-1.41}$ & $0.95^{+0.05}_{-0.06}$ & $2.21^{+0.35}_{-0.54}$ & $-0.90^{+0.17}_{-0.07}$ & $0.44^{+0.15}_{-0.17}$ & $0.75^{+0.09}_{-0.12}$ & 13.1/42 \\
F: no $E(B-V)$ prior & $7.10^{+0.78}_{-0.82}$ & $0.98^{+0.04}_{-0.04}$ & $2.07^{+0.26}_{-0.41}$ & $-0.89^{+0.15}_{-0.08}$ & $0.39^{+0.09}_{-0.12}$ & $0.70^{+0.06}_{-0.09}$ & 11.1/42 \\
Photosphere only (M1)\textsuperscript{b} & 12.68 & 1.25 & \ldots & \ldots & 0 & 0 & 65.1/43 \\
\bottomrule
\end{tabular}}
\par\smallskip
\begin{minipage}{0.96\linewidth}\footnotesize
\textit{Note.} Median and 16--84\% ranges from an affine-invariant ensemble sampler (acceptance 0.49, $\hat R\leq1.013$). The default priors are $E(B-V)=0.84\pm0.08$, $R_\star=6.7\pm0.9$ R$_\odot$ and $d=2.55\pm0.20$ kpc. Errors per bin include a 7\% calibration systematic. Changing $T_{\rm eff}$ between 26\,000 and 32\,000 K changes the best fit by less than the quoted uncertainties.\par
\textsuperscript{a} Scenario C and D are priors on $E(B-V)$ from the literature (Table~\ref{tab:lit}); E and F drop the stated prior.\par
\textsuperscript{b} Photosphere only, no priors, $d=2.55$ kpc: the fit requires $R_\star=12.7$ R$_\odot$ and $E(B-V)=1.25$ and is rejected.\par
\textsuperscript{c} $F_\lambda=A_d\times10^{-13}(\lambda/1\,\mu{\rm m})^{q-2}$ erg s$^{-1}$ cm$^{-2}$ \AA$^{-1}$ before reddening.\par
\textsuperscript{d} The excess slope sits at its lower bound ($q\geq-1$), so the excess should be treated as empirical.\par
\end{minipage}
\end{table*}

\begin{table*}[tbp]
\centering
\caption{Robustness of the SED decomposition. \label{tab:robust}}
\footnotesize
\fitwidth{%
\begin{tabular}{lccccccc}
\toprule
Model & $R_\star$ & $E(B-V)$ & $R_V$ & $f_{\rm disk}(V)$ & $f_{\rm disk}(K)$ & $\chi^2$/dof\textsuperscript{b} \\
 & (R$_\odot$) & (mag) &  &  &  & \\
\midrule
Photosphere only, free $R_\star$, $R_V=3.1$ & $12.7$ & $1.25$ & 3.1 & 0 & 0 & 65/43 \\
Photosphere only, free $R_\star$, $R_V$ free & $13.6$ & $0.76$ & 5.0\textsuperscript{a} & 0 & 0 & 19/42 \\
Photosphere only, free $R_\star$, $R_V$ and slope free & $13.2$ & $0.74$ & 5.0\textsuperscript{a} & 0 & 0 & 16/41 \\
Photosphere only, $R_\star=6.7$ R$_\odot$ fixed, $R_V=3.1$ & 6.7 & $0.61$ & 3.1 & 0 & 0 & 1754/44 \\
Photosphere only, $R_\star=6.7$ R$_\odot$ fixed, $R_V$ free & 6.7 & $1.04$ & 2.0\textsuperscript{a} & 0 & 0 & 1517/43 \\
Photosphere only, $R_\star=6.7$ R$_\odot$ fixed, $R_V$ and slope free & 6.7 & $0.87$ & 2.0\textsuperscript{a} & 0 & 0 & 1179/42 \\
Photosphere + disk excess: default priors & $6.70^{+0.73}_{-0.75}$ & $0.95^{+0.04}_{-0.03}$ & 3.1 & $0.44^{+0.09}_{-0.10}$ & $0.74^{+0.06}_{-0.07}$ & 11/40 \\
Photosphere + disk excess: + $R_V$ free & $7.31^{+0.88}_{-0.89}$ & $0.89^{+0.06}_{-0.06}$ & $3.43^{+0.31}_{-0.26}$ & $0.37^{+0.11}_{-0.10}$ & $0.68^{+0.09}_{-0.10}$ & 10/39 \\
Photosphere + disk excess: + calibration slope & $6.71^{+0.76}_{-0.81}$ & $0.95^{+0.04}_{-0.04}$ & 3.1 & $0.44^{+0.11}_{-0.11}$ & $0.75^{+0.07}_{-0.08}$ & 11/39 \\
Photosphere + disk excess: + $R_V$ + slope & $7.15^{+0.89}_{-0.89}$ & $0.88^{+0.06}_{-0.06}$ & $3.49^{+0.33}_{-0.30}$ & $0.40^{+0.11}_{-0.11}$ & $0.71^{+0.08}_{-0.09}$ & 10/38 \\
Photosphere + disk excess: + $R_V$ + slope, 3\% floor & $7.71^{+0.73}_{-0.76}$ & $0.88^{+0.04}_{-0.04}$ & $3.69^{+0.23}_{-0.21}$ & $0.35^{+0.09}_{-0.10}$ & $0.65^{+0.08}_{-0.10}$ & 50/38 \\
\bottomrule
\end{tabular}}
\par\smallskip
\begin{minipage}{0.96\linewidth}\footnotesize
\textit{Note.} All fits use $d=2.55$ kpc ($d$ is also fitted, with its prior, in the disk-excess models) and the 45 binned continuum points. The first six rows are best fits; the disk-excess rows give the median and 16--84\% range of the posterior (default priors on $E(B-V)$, $R_\star$ and $d$; slope prior $0\pm10$\%, $R_V$ uniform in 2--5). ``slope'' is a free linear multiplicative slope of the calibration across 6000--22\,000~\AA. Errors have a 7\% per-bin floor except where stated.\par
\textsuperscript{a} At the edge of the allowed range ($2\leq R_V\leq5$): the fit is driven to an extreme value.\par
\textsuperscript{b} Data $\chi^2$ only (priors excluded). The disk-excess fits have $\chi^2$/dof $\ll1$ with the 7\% floor, so that floor is conservative (about $\times$2 too large); the 3\% floor row gives $\chi^2$/dof $\approx1.5$.\par
\end{minipage}
\end{table*}

\begin{table*}[tbp]
\centering
\caption{Sensitivity of the SED decomposition to the photospheric model. \label{tab:teff}}
\footnotesize
\fitwidth{%
\begin{tabular}{llcccccccc}
\toprule
$T_{\rm eff}$ & $\log g$ & \multicolumn{3}{c}{Photosphere only, free $R_\star$} & $\chi^2$ at & \multicolumn{4}{c}{Photosphere $+$ disk excess (best fit)} \\
(K) &  & $R_\star$ (R$_\odot$) & $E(B-V)$ & $\chi^2$ & $R_\star=6.7$ & $R_\star$ (R$_\odot$) & $E(B-V)$ & $f_{\rm disk}(V)$ & $f_{\rm disk}(K)$ \\
\midrule
24\,000 & 4.0 & $14.7$ & $1.20$ & 61 & 2290 & $6.7$ & $0.92$ & $0.59$ & $0.81$ \\
26\,000 & 4.0 & $14.0$ & $1.22$ & 63 & 2110 & $6.6$ & $0.93$ & $0.57$ & $0.80$ \\
28\,000 & 4.0 & $13.3$ & $1.23$ & 64 & 1940 & $6.5$ & $0.94$ & $0.54$ & $0.79$ \\
30\,000 & 3.5 & $12.3$ & $1.25$ & 65 & 1640 & $6.4$ & $0.95$ & $0.49$ & $0.76$ \\
30\,000 & 4.0 & $12.7$ & $1.25$ & 65 & 1750 & $6.4$ & $0.95$ & $0.51$ & $0.77$ \\
30\,000 & 4.5 & $12.9$ & $1.25$ & 65 & 1820 & $6.4$ & $0.95$ & $0.52$ & $0.78$ \\
32\,000 & 4.0 & $12.0$ & $1.26$ & 65 & 1560 & $6.3$ & $0.96$ & $0.47$ & $0.75$ \\
34\,000 & 4.0 & $11.4$ & $1.26$ & 65 & 1380 & $6.2$ & $0.97$ & $0.43$ & $0.74$ \\
two-zone\textsuperscript{a} & --- & $13.1$ & $1.24$ & 64 & 1870 & $6.4$ & $0.95$ & $0.53$ & $0.78$ \\
\bottomrule
\end{tabular}}
\par\smallskip
\begin{minipage}{0.96\linewidth}\footnotesize
\textit{Note.} Castelli--Kurucz models, $R_V=3.1$, $d=2.55$~kpc, 7\% error floor, 45 bins; $\chi^2$ is the data term only. The disk-excess columns are least-squares fits with the default priors on $R_\star$, $d$ and $E(B-V)$; they are best fits, so they differ slightly from the posterior medians of Table~\ref{tab:sed} ($f_{\rm disk}(V)=0.44$, $f_{\rm disk}(K)=0.74$ at 30\,000~K, $\log g=4$).\par
\textsuperscript{a} Equal-area mixture of a 32\,000~K, $\log g=4.0$ and a 24\,000~K, $\log g=3.5$ atmosphere, as a crude proxy for the gravity darkening of a rapidly rotating star.\par
\end{minipage}
\end{table*}

\subsection{Differences in Both Observations and a possible red shoulder}\label{sec:redshoulder}
\begin{figure*}
\centering
\includegraphics[width=0.85\textwidth]{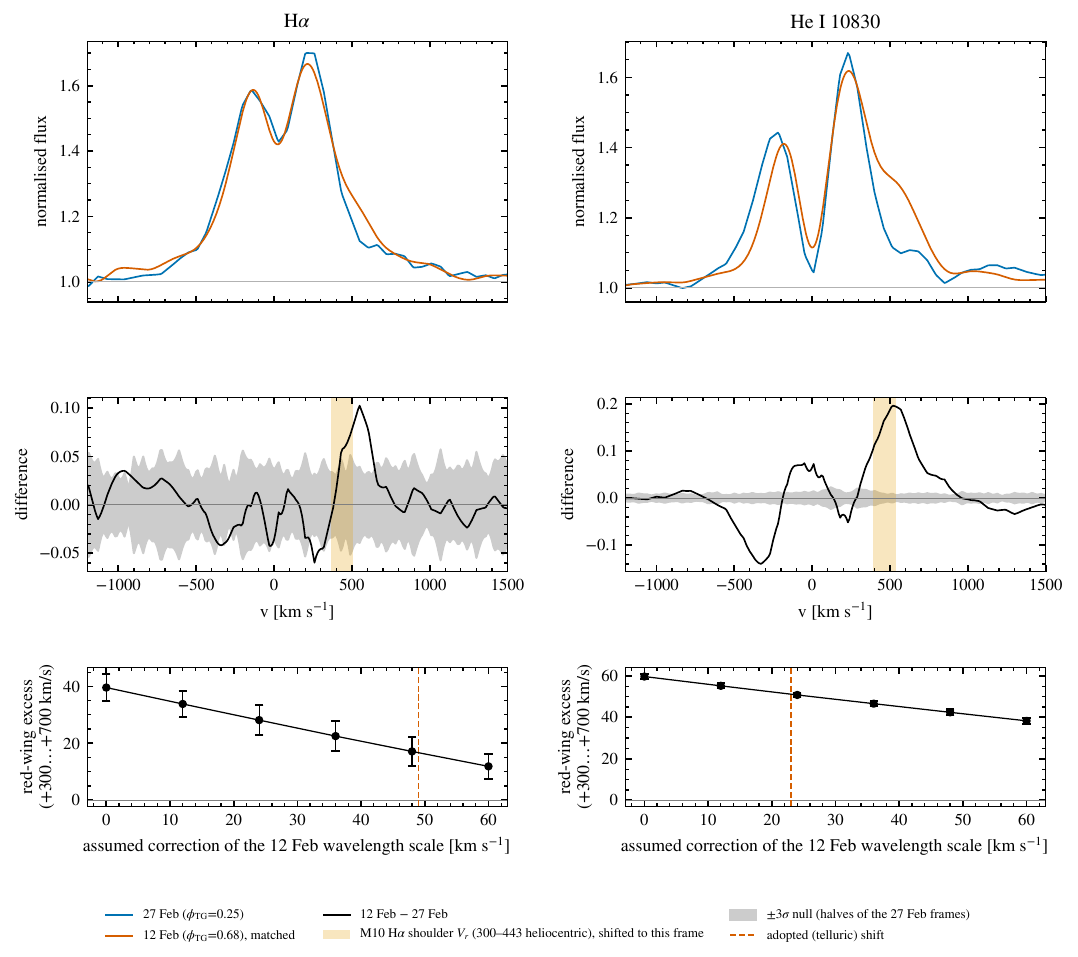}
\caption{Resolution- and wavelength-matched comparison of the H$\alpha$ (left) and \ion{He}{1}~$\lambda$10830 (right) profiles. Top: 27 February ($\phi_{\rm TG}=0.25\pm0.07$) and 12 February ($\phi_{\rm TG}=0.68\pm0.07$). Middle: the difference (12 February minus 27 February), the $\pm3\sigma$ statistical null from splitting the 27 February frames in halves, and the H$\alpha$ red-shoulder velocity range of \citet{mcswain10}. Bottom: the red-wing excess ($+300$ to $+700$~\kms) as a function of the assumed correction of the 12 February wavelength scale; the dashed line marks the correction adopted from telluric lines. Velocities are in the 27 February pipeline frame (see the caption of Figure~\ref{fig:prof}); the shaded band is the heliocentric range of \citet{mcswain10} (300--443~\kms), shifted into this frame by the offsets above (a heliocentric frame for their velocities is assumed).}\label{fig:red}
\end{figure*}

Besides the changes in peak separation (Section~\ref{sec:kin}), the line wings differ between observations. After shifting the 12 February wavelengths by $-49$~\kms\ (H$\alpha$) and $-23$~\kms\ (\ion{He}{1}~$\lambda$10830) and smoothing them to the resolution of 27 February (Section~\ref{sec:nights}), both lines show extra emission on 12 February at positive velocity (Figure~\ref{fig:red}). A Gaussian fit to the difference profile gives $V=545\pm11$~\kms\ (FWHM $180\pm17$~\kms, amplitude 0.10 of the continuum) for H$\alpha$ and $537\pm2$~\kms\ (FWHM $288\pm6$~\kms, amplitude 0.19) for \ion{He}{1}~$\lambda$10830, in the 27 February pipeline frame. Subtracting the zero-point offsets of that frame ($+45$ and $+72$~\kms; Section~\ref{sec:nights}) and the heliocentric correction ($-22$~\kms) gives $+478\pm30$~\kms\ for H$\alpha$ and $+443\pm25$~\kms\ for \ion{He}{1}, where the errors combine the fit, the zero point (about $\pm20$~\kms) and the dependence on the adopted shift and kernel (516--547~\kms\ for H$\alpha$ and 529--542~\kms\ for \ion{He}{1} over shifts of 0--60~\kms\ and Gaussian, Moffat ($\beta=2.5$) and top-hat-plus-Gaussian kernels). The excess integrated over $+300$ to $+700$~\kms\ is $17\pm4$ (H$\alpha$) and $51\pm1$ (\ion{He}{1}) as the integral $\int(F/F_c-1)\,dv$ in km~s$^{-1}$, compared with a statistical null scatter of 3.1 and 0.8 from splitting the 27 February frames into halves. The equivalent width of the fitted excess is $-0.4$~\AA\ in H$\alpha$ (4\% of the line) and $-2.1$~\AA\ in \ion{He}{1} (16\% of the line).

Because a leftover wavelength offset or an imperfect smoothing kernel can mimic a red excess, we tested the result in four ways (Appendix~\ref{app:tests}). (i) We fitted the 12 February profile with the 27 February profile shifted, smoothed and rescaled, with the red wing ($+250$ to $+900$~\kms) excluded from the fit. The best-fit shift is $+48$~\kms\ for H$\alpha$, in agreement with the telluric value of $+49$~\kms, and $+38$~\kms\ for \ion{He}{1}~$\lambda$10830, which is 15~\kms\ above the telluric value of $+23$~\kms. The red-wing residual remains: $+21\pm3$ for H$\alpha$ (null scatter 4.3) and $+50.1\pm0.7$ for \ion{He}{1} (null 0.5). The blue-side deficit seen in the raw difference vanishes for H$\alpha$ (residual $-0.3$) but remains for \ion{He}{1} ($-18$), so for H$\alpha$ the deficit was a shift artifact. (ii) The excess is positive in each of the 8 frames of 12 February in both lines (H$\alpha$: 2--33, mean $17.5\pm3.7$; \ion{He}{1}: 46--54, against frame-to-frame scatter of 7.7 and 2.4 for the 27 February frames), but two of the eight H$\alpha$ frames (2 and 4) are within that scatter. (iii) It is insensitive to the kernel shape: 16--18 (H$\alpha$) and 51 (\ion{He}{1}) for the three kernels, and 14 and 50 with no smoothing. (iv) It remains positive for any wavelength correction from 0 to 60~\kms, but its size changes by a factor of three in H$\alpha$ (12--40) and 1.6 in \ion{He}{1} (38--60; Figure~\ref{fig:red}, bottom). The H$\alpha$ excess is therefore only about $5\sigma_{\rm null}$ at the adopted shift and $4\sigma_{\rm null}$ at a shift of 60~\kms. Photospheric absorption lines, which should not change, retain residuals after matching that are 1.8--2.5 times the null, with rms amplitudes of 0.012--0.061 of the continuum; for \ion{He}{1}~$\lambda\lambda$5876 and 7065 these are comparable to the amplitude of the H$\alpha$ excess (0.10), so the statistical null is not the full uncertainty. No corresponding feature is evident in \ion{He}{1}~$\lambda$6678 (Figure~\ref{fig:prof}). None of these tests can exclude an effect specific to the 0.5\arcsec\ observations.

\section{Discussion}\label{sec:disk}
We separate the direct measurements (line profiles, equivalent widths, peak separations, the SED excess), the model-dependent estimates (disk radii, disk fractions and orbital comparisons, which depend on inclination, stellar radius, distance, reddening and eccentricity), and the speculative interpretations (the nature of the red excess and of the compact object), and label them as such below.

\subsection{Disk truncation and the orbit}\label{sec:truncation}
\begin{figure*}
\centering
\includegraphics[width=\textwidth]{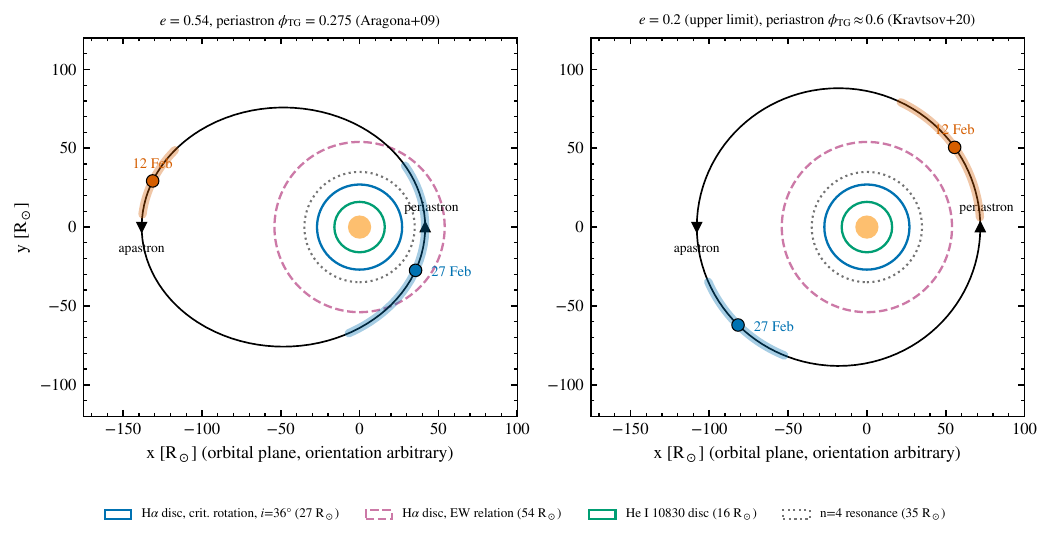}
\caption{Orbit of the compact object in the orbital plane (orientation arbitrary) for the radial-velocity solution (left) and the polarimetric upper limit on the eccentricity (right), with the disk radii from the H$\alpha$ peak separation for a critically rotating star with $v\sin i=349$~\kms\ ($i=36^\circ$; 27~\Rsun, within the 24--30~\Rsun\ range of Table~\ref{tab:kin}; the Keplerian radius is 13--54~\Rsun\ for $i=25^\circ$--$60^\circ$), the H$\alpha$ equivalent-width relation (54~\Rsun\ for $\mathrm{EW}=-12.2$~\AA, formal uncertainty $\pm25$\%), \ion{He}{1}~$\lambda$10830 (16~\Rsun), and the $n=4$ resonance (35~\Rsun). Dots mark the two epochs and the thick arcs their $\pm0.07$ phase uncertainty. The radii scale with $(v\sin i)^2$ and are indicative.}\label{fig:orbit}
\end{figure*}

Figure~\ref{fig:orbit} places the disk radii on the orbit for the two published solutions. With a mass of $12.5$--15~\Msun\ for the Be star and 1.4~\Msun\ for the compact object, the semi-major axis is 90--95~\Rsun, so the periastron separation is 42--44~\Rsun\ for $e=0.537$ \citep{aragona09} and 72--89~\Rsun\ for $e\leq0.2$ \citep{kravtsov20}, and the $n=4$ resonant truncation radius is 34--37~\Rsun\ (5.1--5.5~$R_\star$), in agreement with the $R_{\rm d}/R_\star=5.1\pm0.8$ of \citet{grundstrom07}. The H$\alpha$ disk from the peak separation depends on the inclination (Section~\ref{sec:kin}): for critical rotation with $v\sin i=349$~\kms\ ($i=36^\circ$) it is 24--30~\Rsun, inside the periastron separation for either orbit, but for $i\gtrsim50^\circ$ it is 42--67~\Rsun\ and reaches the periastron separation of the $e=0.54$ orbit. The larger, equivalent-width-based radii ($48$--54~\Rsun, formal uncertainty $\pm12$~\Rsun, from the relation of \citealt{zamanov16}) overlap it for $e=0.54$ within that uncertainty. Neither reaches the periastron separation of 72~\Rsun\ or more for $e\leq0.2$ unless $i\gtrsim60^\circ$ with the 12 February separation and the larger mass. The conclusion of \citet{zamanov16} that the compact object touches the outer disk at periastron therefore holds for our data only for the radial-velocity orbit and for either the equivalent-width estimate or a high inclination, and the former is the more uncertain: the relation was calibrated on normal Be stars and may not apply to a disk truncated by a companion.

The equivalent-width relations also depend on the reference continuum. The relation of \citet{zamanov16} is calibrated on the observed equivalent widths of normal Be stars, to which our observed $\mathrm{EW}\approx-11$~\AA\ is the appropriate input. The calibration of \citet{grundstrom07} instead refers the equivalent width to the stellar continuum by a factor $(1+\epsilon)$ with $\epsilon=0.54$, which raises their radius from $4.6$ to $5.5\,R_\star$. Our fitted disk fraction at H$\alpha$ (0.5) corresponds to $\epsilon\approx1$ and a photosphere-referenced equivalent width of $\approx-22$~\AA; extrapolating the two radii quoted by those authors (a rough scaling, $R_{\rm d}\propto W^{0.4}$) would give $\approx6\,R_\star$ ($\approx40$~\Rsun), still below the periastron separation of the radial-velocity orbit. The choice of convention thus changes the radius by tens of per cent, and the factor-of-two spread between the peak-separation and equivalent-width estimates remains unresolved.

We agree with the earlier work on the broad picture of a truncated disk. The smaller \ion{He}{1}~$\lambda$10830 radius is consistent with a radial structure in the line-forming region, but, as noted in Section~\ref{sec:kin}, line opacity may contribute to the larger peak separation, so we do not treat it as a measurement of a second radius.

\subsection{Implications for the compact object}\label{sec:co}
Periodic Type~I outbursts in Be/X-ray binaries have been explained in terms of a disk truncated by resonances with the orbit \citep{okazaki01}, and \citet{grundstrom07} applied the same truncation picture to LS~I~+61~303. Such outbursts are defined by the X-ray luminosity, which rises by about an order of magnitude near periastron to peaks of $10^{36}$--$10^{37}$~erg~s$^{-1}$ \citep{reig11}. LS~I~+61~303 shows orbit-modulated radio and $\gamma$-ray emission \citep{taylor82,gregory02}, but its X-ray luminosity is of order $10^{33}$~erg~s$^{-1}$ \citep{sidoli06}, orders of magnitude below that level, and to our knowledge it has not shown Type~I outbursts in that sense (we did not survey the X-ray literature systematically). It is tempting to read this as evidence that the compact object does not accrete, for example a young, fast-spinning neutron star. Whether the absence of outbursts carries that information depends on whether the disk reaches the orbit, and our data allow three cases:
\begin{enumerate}
\item \emph{Small disk} ($R_{\rm d}\lesssim37$~\Rsun: the $n=4$ resonance, the \citealt{grundstrom07} calibration, or the kinematic radius for $i\lesssim45^\circ$) \emph{and $e=0.54$.} Periastron (42--44~\Rsun) lies outside the disk, so little material is available to a compact object that passes the disk edge. The absence of outbursts is expected whether or not the object can accrete and is uninformative.
\item \emph{Large disk} ($R_{\rm d}\gtrsim42$~\Rsun: the equivalent-width relation, 48--54~\Rsun with a formal uncertainty of $\pm12$~\Rsun, or the kinematic radius for $i\gtrsim50^\circ$) \emph{and $e=0.54$.} The compact object would pass through the outer disk at periastron, within that uncertainty. The absence of outbursts is then a genuine puzzle and would favor a compact object that does not accrete efficiently; this is compatible with, but does not by itself demonstrate, a non-accreting or young neutron star (the neutron-star nature is supported independently by the FAST radio pulsations of \citealt{weng22}, which our data neither strengthen nor weaken), since other explanations (for example a disk that is disrupted or too tenuous near the orbit, or accretion that is inefficient for other reasons) would also remove the outbursts.
\item \emph{$e\lesssim0.2$.} The orbit stays at or beyond 72~\Rsun, outside every disk estimate except the largest kinematic radius, and the absence of outbursts is again uninformative.
\end{enumerate}
Our measurements do not decide between cases 1 and 2: that requires the orbital inclination or knowing which disk-size estimate is correct, and the inclination alone moves the kinematic radius from 13 to 54~\Rsun\ (Section~\ref{sec:kin}). The absence of outbursts therefore cannot be used to discriminate between an accreting and a non-accreting compact object from these data, and even for case 2 it would not by itself distinguish the accretion and pulsar-wind scenarios.

\subsection{A possible redshifted component near $\phi_{\rm TG}\approx0.68$}\label{sec:rs}
The 12 February excess lies at $\phi_{\rm TG}=0.68\pm0.07$, inside the range 0.59--0.73 where \citet{mcswain10} saw a transient H$\alpha$ shoulder, whose fitted velocity (300--443~\kms\ at $\phi_{\rm TG}=0.59$--0.63) they found to be inconsistent with the orbital motion of the compact object or of an accretion disk around it; among the origins they discuss are a tidal stream from the disk and emission from the outer disk facing the companion. Our excess has the same sign and phase, and, after the zero-point and heliocentric corrections of Section~\ref{sec:nights}, a velocity of $+478\pm30$~\kms\ in H$\alpha$ and $+443\pm25$~\kms\ in \ion{He}{1}~$\lambda$10830, at or just above the upper end of their range (the frame of their velocities is not stated, and we assume heliocentric). It is also seen in \ion{He}{1}~$\lambda$10830. The two features differ strongly in strength and width, however. In their Table~1 the H$\alpha$ equivalent width rises from about $-10$ to $-11$~\AA\ to between $-14.5$ and $-16.5$~\AA\ at $\phi_{\rm TG}=0.59$--0.67, an increase of 4--6~\AA, and the residual peak has a FWHM of 330--500~\kms\ at $\phi_{\rm TG}=0.59$--0.63. Our H$\alpha$ excess has an equivalent width of $-0.4$~\AA\ (the total equivalent width of $-11.4$ to $-11.8$~\AA\ on 12 February is not elevated) and a FWHM of $180\pm17$~\kms: about a tenth of the strength and half the width. We therefore do not detect the shoulder they described. At most we see a much weaker red component with the same sign and a similar velocity, which may be a different phenomenon or the same one at a different stage of its orbit-to-orbit evolution. \citet{mcswain10} saw no shoulder in \ion{He}{1}~$\lambda$6678, a line that they note is usually formed in the denser inner disk; the 10830 line, which is much stronger in this star, may be a more sensitive probe of low-density gas. The tests of Section~\ref{sec:redshoulder} show that the excess is not a single-frame artifact and not an artifact of the kernel we adopted, and in \ion{He}{1} it is present at any shift. We emphasise, however, that this is a single epoch; that the two nights differ in slit width, seeing, and wavelength scale; that the statistical null does not capture these differences; that the H$\alpha$ excess is only $\approx$4--5 times the null and changes by a factor of three over the plausible range of the zero-point correction; that the best-fit shift for the \ion{He}{1} profile ($+38$~\kms) is 15~\kms\ above the telluric value ($+23$~\kms); and that the phase of the 12 February observation is uncertain by $\pm0.07$, comparable to the width of the reported window. We regard it as a candidate for confirmation, not a detection. We distinguish what is measured (extra emission on 12 February, relative to the matched 27 February profile, in two lines, with the velocity, width and strength given above) from its physical origin, which a single epoch cannot constrain: the possibilities discussed by \citet{mcswain10} (a tidal stream, an asymmetric or perturbed outer disk, or local transient structure) cannot be separated with these data, and we do not favor one. The FAST pulsations of \citet{weng22} were detected at $\phi_{\rm TG}\approx0.6$, close to our 12 February epoch; we note the coincidence but do not link the two, given the $\pm0.07$ phase uncertainty, the sparse FAST coverage, and the single epoch. Observations at $\phi_{\rm TG}\approx0.55$--0.75 with a standard star on each night and the same slit would settle the question, and monitoring through the transition would show whether the component varies orbit to orbit, as \citet{mcswain10} found.

\subsection{Limitations}\label{sec:lim}
The principal limitations are as follows. (i) There are only two epochs, and only one has a flux calibration. (ii) The disk fractions of the SED depend on the stellar radius, distance and reddening, which come from priors, and the excess slope sits at a boundary; the fraction is best read as the range quoted above. (iii) The disk radii depend on the inclination (or, for a critically rotating star, on $v\sin i$, which differs by a factor of three between published values), on the eccentricity, on the estimator used for the peak separation, and on which of two disk-size relations is used. (iv) The orbital phases are uncertain by $\pm0.07$. (v) The absorption-line radial velocities (Appendix~\ref{app:rv}) do not constrain the orbit: the velocity difference between the nights, measured relative to interstellar lines, is $-1\pm16$~\kms\ against $+37$~\kms\ predicted by the radial-velocity orbit of \citet{aragona09}, a marginal difference that is affected by disk emission filling the cores of the \ion{He}{1} lines. (vi) The flux scale carries a 10\% systematic uncertainty and is not corrected for differential extinction or slit losses. (vii) The absolute velocities depend on a telluric zero point that is uncertain by about 20~\kms\ and on the assumption that the near-infrared arc templates are in vacuum; this affects the velocity of the red excess and the absorption-line velocities but not peak separations. (ix) The photospheric model is a single static atmosphere, and the disk fraction changes by about $\pm0.08$ in $V$ over the temperatures tested. (viii) The equivalent-width-based disk radii rely on a relation calibrated on normal Be stars.

\section{Conclusions}\label{sec:conc}
\begin{enumerate}
\item The 27 February spectrum (flux calibrated; $\phi_{\rm TG}=0.25\pm0.07$) and the 12 February profiles ($\phi_{\rm TG}=0.68\pm0.07$) show H$\alpha$ and \ion{He}{1}~$\lambda$10830 in double-peaked emission ($\mathrm{EW}\approx-11$ to $-12$ and $-12$ to $-15$~\AA), weak Br and \ion{O}{1} emission, and photospheric \ion{He}{1} and Paschen absorption. The H$\alpha$ equivalent width is typical of the long-term mean. The peak separations are 7--14\% smaller on 12 February in both lines, for a reason we cannot establish.
\item The \ion{He}{1}~$\lambda$10830 peaks are 1.2--1.3 times further apart than the H$\alpha$ peaks on both nights, consistent with a more compact line-forming region, although line opacity may contribute.
\item For the adopted stellar radius and distance, a reddened B0\,V photosphere falls well short of the observed SED; photosphere-only fits need $R_\star\approx11$--15~\Rsun\ for every treatment of $R_V$, calibration slope, $T_{\rm eff}$ and $\log g$. With an empirical disk excess the disk supplies 33--44\% of the continuum in $V$ and 65--75\% in $K$ across the variants tested, for the spectral-type radius, with a further $\pm0.08$ in $V$ from the unknown temperature; the stellar radius and distance are prior-limited, and the $V$-band fraction falls to 22\% at $R_\star=8.5$~\Rsun\ and to zero near 12~\Rsun. The total $M_V$ is consistent with a B0--B0.5\,V star plus a disk only for the higher reddening, $E(B-V)\approx0.95$, that the fit prefers.
\item The kinematic disk radius depends on the unknown inclination (13--54~\Rsun\ for $25^\circ$--$60^\circ$), and the equivalent-width relations give 31--54~\Rsun. The disk reaches the periastron separation (within a formal $\pm12$~\Rsun) only for the radial-velocity orbit and either the equivalent-width radius or a high inclination, and not for the low eccentricity from polarimetry. The absence of Type~I-like X-ray outbursts is informative about the compact object only in the former case, which these data cannot establish, and would not by itself distinguish accretion from a pulsar wind. The radii above do not depend on critical rotation.
\item The pipeline wavelengths of the near-infrared orders are offset by about $+70$~\kms\ from air wavelengths (consistent with vacuum arc templates), and the telluric lines show that the 12 February spectra read redder than those of 27 February by $+23$~\kms\ in the \ion{He}{1}~$\lambda$10830 region and $+49$~\kms\ in the H$\alpha$ region, which is not explained by the arc calibration. After applying these shifts and matching the resolution, the 12 February profiles show extra red emission at $+478\pm30$~\kms\ (H$\alpha$) and $+443\pm25$~\kms\ (\ion{He}{1}; heliocentric), positive in every frame, at a phase where a red shoulder was reported previously. It is about a tenth of the strength and half the width of that shoulder in H$\alpha$, and the H$\alpha$ excess is only $\approx$4--5 times the null and changes by a factor of three with the adopted shift. This single-epoch result needs confirmation.
\end{enumerate}

\section*{Acknowledgments}
This research is Based on observations obtained with the 3.6~m Devasthal Optical Telescope (DOT), operated by the Aryabhatta Research Institute of Observational Sciences (ARIES), using TANSPEC, we thank the facilities and management staff. This research has made use of the SIMBAD database and the VizieR catalogue access tool operated at CDS, Strasbourg, and of NASA's Astrophysics Data System. Claude AI has been used for language editing and coding related to the data analysis.

\medskip\noindent\textit{Facility:} DOT (TANSPEC)
\par\noindent\textit{Software:} Python, NumPy, SciPy, Astropy, Matplotlib, Jupyter, a PyTANSPEC-based reduction pipeline

\section*{Data availability}
The reduced per-frame and stacked spectra, the line measurements, and the notebooks and scripts that produce every table and figure are available from the corresponding author on reasonable request; the raw TANSPEC data are held in the DOT archive.

\appendix
\counterwithin{figure}{section}\counterwithin{table}{section}\counterwithin{equation}{section}
\renewcommand{\thefigure}{\thesection\arabic{figure}}
\renewcommand{\thetable}{\thesection\arabic{table}}
\renewcommand{\theequation}{\thesection\arabic{equation}}
\section{Individual frames}\label{app:frames}

\begin{figure*}
\centering
\includegraphics[width=0.9\textwidth]{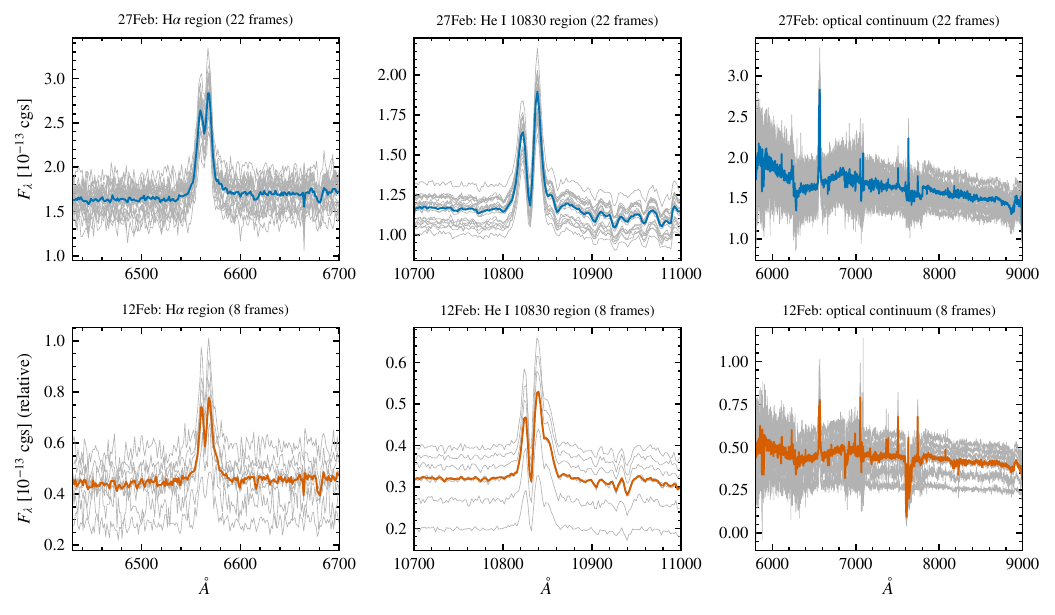}
\caption{Individual frames (grey) and exposure-weighted stacks (color) for 27 February (top) and 12 February (bottom; relative flux) in the H$\alpha$ and \ion{He}{1}~$\lambda$10830 regions and across the optical continuum.}\label{fig:frames}
\end{figure*}

Figure~\ref{fig:frames} shows the individual frames behind the stacks. On 12 February the flux level varies by up to a factor of two between frames, so only the line shapes from that night are used.

\section{SED posterior}\label{app:post}

\begin{figure}
\centering
\includegraphics[width=\columnwidth]{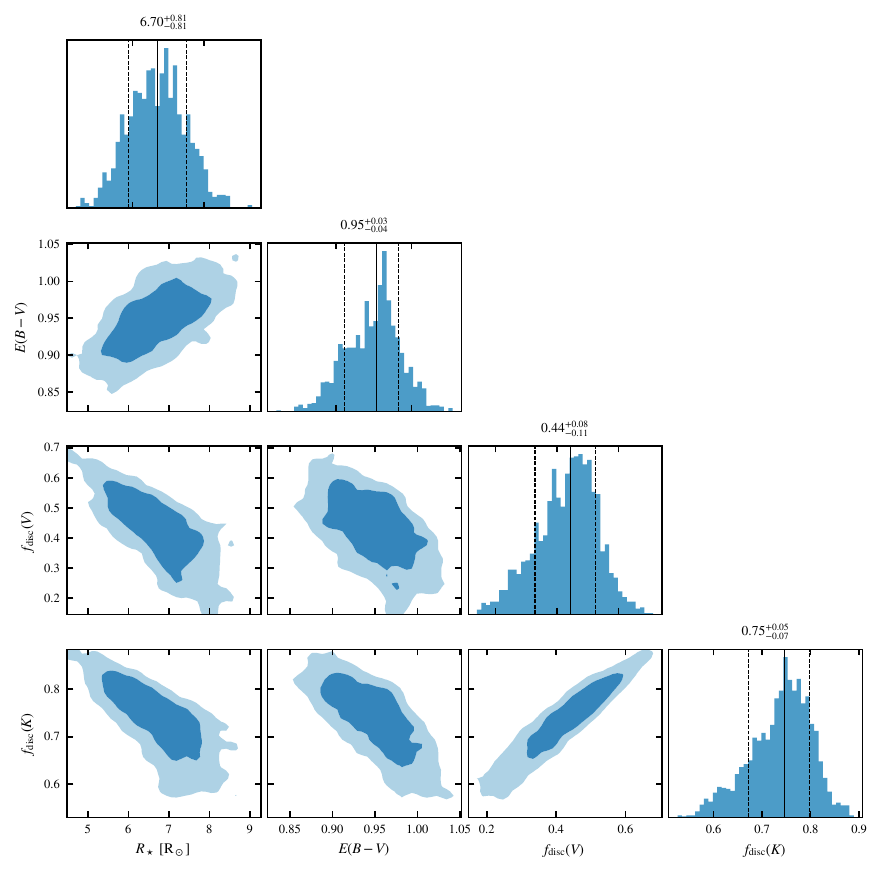}
\caption{Posterior distributions (default priors) of the stellar radius, reddening, and the disk fractions at $V$ and $K$. Contours enclose 68\% and 95\% of the samples.}\label{fig:post}
\end{figure}

Figure~\ref{fig:post} shows the posterior distributions of the stellar radius, reddening, and disk fractions in $V$ and $K$ for the default priors. The disk fractions are anticorrelated with the stellar radius and reddening, as expected from the degeneracy discussed in Section~\ref{sec:sed}.

\section{Disk fraction versus the assumed stellar radius}\label{app:rad}

\begin{figure}
\centering
\includegraphics[width=\columnwidth]{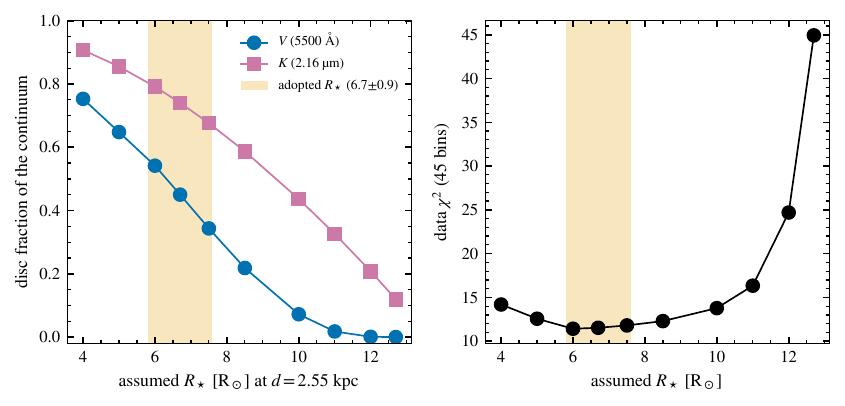}
\caption{Disk fraction of the continuum in $V$ and $K$ (left) and data $\chi^2$ (right) as a function of the assumed stellar radius at $d=2.55$~kpc. The band is the adopted $R_\star=6.7\pm0.9$~\Rsun; for another distance rescale $R_\star$ by $d/2.55$~kpc.}\label{fig:rad}
\end{figure}

Figure~\ref{fig:rad} shows the disk fractions in $V$ and $K$ for stellar radii from 4 to 12.7~\Rsun\ at $d=2.55$~kpc, with the reddening prior ($0.84\pm0.08$) retained and the excess free, together with the data $\chi^2$. The fit is acceptable over the whole range 4--10~\Rsun, so the data constrain the combination $R_\star/d$ only through the flux level, and the disk fraction follows from the difference between the observed flux and that of a star of the assumed size.

\section{Robustness tests of the red-wing excess}\label{app:tests}

\begin{figure*}
\centering
\includegraphics[width=\textwidth]{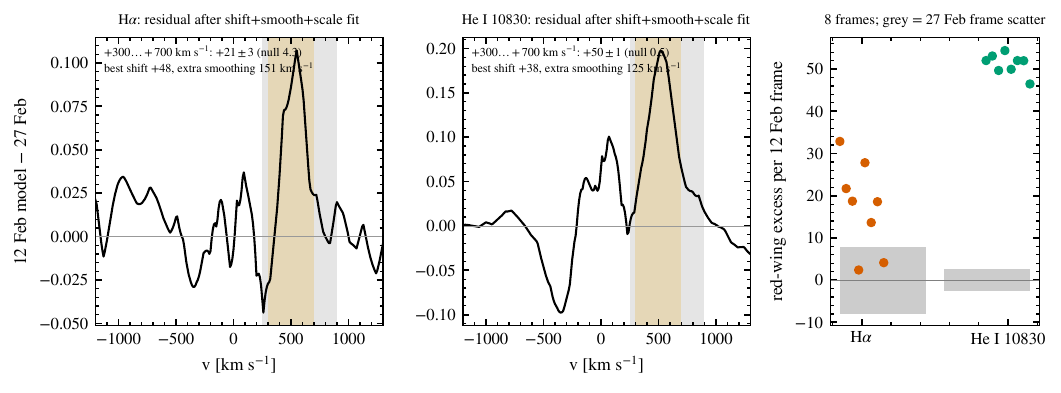}
\caption{Robustness of the 12 February red-wing excess. Left, center: residuals after a shift$+$smoothing$+$scale fit to the 27 February profile that excludes $+250$ to $+900$~\kms\ (grey). Right: red-wing excess ($+300$ to $+700$~\kms) in each of the eight 12 February frames; the grey bands show the frame-to-frame scatter of the 27 February frames.}\label{fig:rtest}
\end{figure*}

Figure~\ref{fig:rtest} shows two of the tests of Section~\ref{sec:redshoulder}. Left and center: the residual after fitting the 12 February profile with the 27 February profile shifted, smoothed and rescaled, with the interval $+250$ to $+900$~\kms\ (grey) excluded from the fit; the red-wing residual (orange band) remains. Right: the red-wing excess in each of the eight 12 February frames, compared with the scatter of the same statistic for the 27 February frames (grey).

\section{Differential radial-velocity test}\label{app:rv}

\begin{figure}
\centering
\includegraphics[width=\columnwidth]{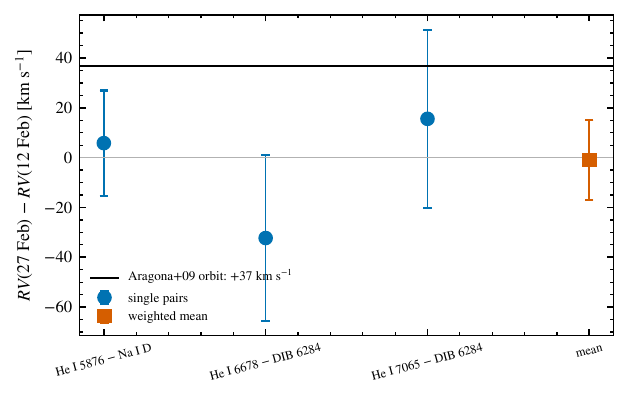}
\caption{Differential \ion{He}{1} velocities between the two nights, each measured relative to an interstellar line in the same spectrum, compared with the prediction of the \citet{aragona09} orbit (horizontal line).}\label{fig:rv}
\end{figure}

Absolute velocities from the \ion{He}{1} absorption lines are limited by the wavelength zero point of each night (Section~\ref{sec:nights}: $15$--$49$~\kms\ offset between nights depending on the order, and $\pm20$~\kms\ between orders). To cancel it, we measured the velocities of \ion{He}{1}~$\lambda$5876 relative to interstellar \ion{Na}{1}~D, and of \ion{He}{1}~$\lambda\lambda$6678 and 7065 relative to the 6284~\AA\ diffuse interstellar band, in the same spectrum. The velocity differences between 27 and 12 February are $+6\pm21$, $-32\pm33$, and $+16\pm36$~\kms\ (weighted mean $-1\pm16$~\kms), compared with $+37$~\kms\ predicted by the orbit of \citet{aragona09} (Figure~\ref{fig:rv}). The discrepancy is about $2\sigma$ with errors that are probably optimistic, because the interstellar band is broad (FWHM $\approx430$~\kms), \ion{Na}{1}~D is noisy on 12 February, and disk emission fills the \ion{He}{1} cores differently at each phase. Because the semi-amplitude is only $\approx20$~\kms\ at our resolution, the test cannot distinguish between the two published orbits.

\section{Adopted literature parameters}\label{app:lit}

Table~\ref{tab:lit} lists the literature parameters adopted in this paper.

\begin{table*}[tbp]
\centering
\caption{Literature parameters adopted. \label{tab:lit}}
\footnotesize
\fitwidth{%
\begin{tabular}{lll}
\toprule
Quantity & Value & Reference \\
\midrule
Orbital period & $26.4960\pm0.0028$ d & \citet{gregory02} \\
Epoch of reference ($\phi_{\rm TG}=0$) & JD 2443366.775 & \citet{taylor82}, as used by \citet{aragona09} \\
Eccentricity & $0.537\pm0.034$ & \citet{aragona09} \\
 & $<0.2$ (best fit 0.06) & \citet{kravtsov20} \\
Periastron phase $\phi_{\rm TG}$ & 0.275 & \citet{aragona09} \\
 & $\approx0.6$ & \citet{kravtsov20} \\
$K_1$, $\gamma$, $\omega$ & 19.6 km s$^{-1}$, $-41.4$ km s$^{-1}$, $40.5^\circ$ & \citet{aragona09} \\
Be-star radius & $6.7\pm0.9$ R$_\odot$ & \citet{grundstrom07} \\
Be-star mass & $12.5\pm2.5$ M$_\odot$ & \citet{casares05,grundstrom07} \\
$v\sin i$ & $349\pm6$ km s$^{-1}$ & \citet{zamanov16}\textsuperscript{b} \\
 & $360\pm25$ km s$^{-1}$ & \citet{hutchings81}, as quoted by \citet{grundstrom07} \\
 & 113 km s$^{-1}$ (not adopted) & \citet{casares05} \\
$E(B-V)$ & $0.84\pm0.08$ (published range 0.65--0.93) & \citet{zamanov16} \\
Distance & $2.55\pm0.20$ kpc & \citet{gaia21,lindegren21}\textsuperscript{a} \\
H$\alpha$ red shoulder & seen at $\phi_{\rm TG}=0.59$--0.73; $V_r=300$--443 km s$^{-1}$ at $\phi_{\rm TG}=0.59$--0.63 & \citet{mcswain10} \\
\bottomrule
\end{tabular}}
\par\smallskip
\begin{minipage}{0.96\linewidth}\footnotesize
\textsuperscript{a} Gaia EDR3 parallax $0.378\pm0.013$ mas: $1/\varpi=2.65$ kpc without correction and $2.4$--2.5 kpc after adding a zero-point offset of 0.02--0.04 mas (order of magnitude for a star of this brightness; \citealt{lindegren21}). We adopt $2.55\pm0.20$ kpc, which spans these values and the parallax error ($\pm0.09$ kpc). The offset was not computed with the full recipe of \citet{lindegren21}.\par
\textsuperscript{b} \citet{zamanov16} adopt this value, citing \citet{hutchings81} and a 2013 paper by Zamanov et al.\ that we did not check. Lower values were measured by \citet{casares05} (113 km s$^{-1}$) and \citet{grundstrom07} (104 km s$^{-1}$, as quoted by \citealt{mcswain10}); see Section~\ref{sec:kin}.\par
\end{minipage}
\end{table*}

\bibliography{refs}
\bibliographystyle{plainnat}

\end{document}